\documentclass[11pt]{amsart}
\usepackage{amsmath,amssymb,amsthm}
\usepackage[margin=1.1in]{geometry}
\usepackage{tikz}
\usetikzlibrary{calc}
\usepackage{hyperref}

\numberwithin{equation}{section}
\theoremstyle{plain}
\newtheorem{thm}{Theorem}[section]
\newtheorem{prop}[thm]{Proposition}
\newtheorem{lem}[thm]{Lemma}
\newtheorem{cor}[thm]{Corollary}
\theoremstyle{remark}
\newtheorem{rem}[thm]{Remark}
\newtheorem*{rem*}{Remark}

\newcommand{\RR}{\mathbb{R}}
\newcommand{\ZZ}{\mathbb{Z}}
\newcommand{\CC}{\mathbb{C}}
\newcommand{\TT}{\mathbb{T}}
\newcommand{\QQ}{\mathbb{Q}}
\newcommand{\cA}{\mathcal{A}}
\newcommand{\cB}{\mathcal{B}}
\newcommand{\cE}{\mathcal{E}}
\newcommand{\cF}{\mathcal{F}}
\newcommand{\cH}{\mathcal{H}}
\newcommand{\cK}{\mathcal{K}}
\newcommand{\cM}{\mathcal{M}}
\newcommand{\cN}{\mathcal{N}}
\newcommand{\cP}{\mathcal{P}}
\newcommand{\cS}{\mathcal{S}}
\newcommand{\cU}{\mathcal{U}}
\newcommand{\cV}{\mathcal{V}}
\newcommand{\one}{\mathbf{1}}
\newcommand{\markedtriangle}[5]{
  \draw (#1)--(#2)--(#3)--cycle;
  \coordinate (cen) at (barycentric cs:#1=1,#2=1,#3=1);
  \node at (cen) {$#4$};
  \coordinate (sa) at ($(#1)!#5!(#2)$);
  \coordinate (sb) at ($(#1)!#5!(#3)$);
  \node at ($(sa)!0.5!(sb)$) {$\ast$};
}
\tikzset{vertex/.style={circle,fill,inner sep=0pt,minimum size=3pt},
  move/.style={->,shorten >=2pt,shorten <=2pt}}
\DeclareMathOperator{\sgn}{sgn}
\DeclareMathOperator{\spn}{span}
\DeclareMathOperator{\Tr}{Tr}

\DeclareMathOperator{\sech}{sech}
\DeclareMathOperator{\Ima}{Im}
\DeclareMathOperator{\Sym}{Sym}

\begin{document}

\title[Strong universality of the AK gates]{Strong universality\\ of the Andersen--Kashaev TQFT}
\author{J{\o}rgen Ellegaard Andersen}
\address{Centre for Quantum Mathematics, Department of Mathematics and Computer Science (IMADA), University of Southern Denmark,
Campusvej 55, 5230 Odense M, Denmark}
\email{jea@sdu.dk}
\author{Konstantin Wernli}
\address{Centre for Quantum Mathematics, Department of Mathematics and Computer Science (IMADA), University of Southern Denmark,
Campusvej 55, 5230 Odense M, Denmark}
\email{kwernli@imada.sdu.dk}
\date{}
\thanks{This work was supported by the ReNewQuantum ERC Synergy grant agreement No. 810573, the Simons Foundation collaboration grant
on New Structures in Low-Dimensional Topology,
CLUSTEC from the Horizon Europe program No. 101080173 and Innovation Fund Denmark
through the Grand Solutions project TopQC2X (Topological Photonic Quantum Computing
and its Applications) grant no. 3200-00030B.
K.~Wernli was supported by a Sapere Aude grant from the Independent Research Fund Denmark, grant ID 10.46540/4251-00015B}
\subjclass[2020]{46L10, 47A15, 81P68}
\keywords{Andersen--Kashaev gates, strong universality, irreducibility, quantum dilogarithm, unitary control, quantum computing}

\begin{abstract}
For every real $b>0$ and every number of modes $m\ge2$, we prove that the group generated by the Andersen--Kashaev gates $A_j$ and
$T_{ij}$, together with permutations of the modes, is strongly dense in $U(L^2(\RR^m))$. Thus every unitary can be approximated on
any prescribed finite-dimensional input space by a single finite word in these gates, without additional scalar phases or auxiliary
modes. We also give an independent proof that the group acts irreducibly. We expect these results to be relevant for the development
of topological error-correcting codes for continuous-variable quantum computing.
\end{abstract}

\maketitle

\section{Introduction and main results}

A foundational result in topological quantum computation is the theorem of Freedman, Larsen and Wang that, for sufficiently many
strands, the Jones representations of the braid group arising from $SU(2)$ Chern--Simons theory are projectively dense on each
irreducible sector at every level other than $1$, $2$ and $4$ \cite{FLW1,FLW2}. Together with the efficient simulation of unitary
topological modular functors by quantum circuits \cite{FKW}, this shows that topological quantum computation is equivalent to the
quantum circuit model; see also \cite{Kitaev,FKLW}. These results underlie a major effort to realize topological quantum computation,
both in hardware, through non-abelian anyons \cite{Nayak}, and in software, through topological error-correcting codes. They concern
the discrete-variable setting, in which the Hilbert spaces are finite-dimensional.

In this paper we prove a density theorem in the continuous-variable setting, for the elementary operators of the Andersen--Kashaev (or
Teichm\"uller) TQFT \cite{AK1,AK5}. They act on a tensor product of $m$ copies of $L^2(\RR)$, called \emph{modes}. For every real $b>0$
and every integer $m\ge2$, the one-mode gates $A_j$, the two-mode gates $T_{ij}$ with $i\neq j$, and the permutations of the modes
generate a group $\Gamma_{b,m}$ that is dense in $U(L^2(\RR^m))$ in the strong operator topology. Thus every unitary can be approximated
arbitrarily well on any prescribed finite-dimensional subspace by a single finite word in the gates and their inverses, without
additional scalar phases or auxiliary modes.

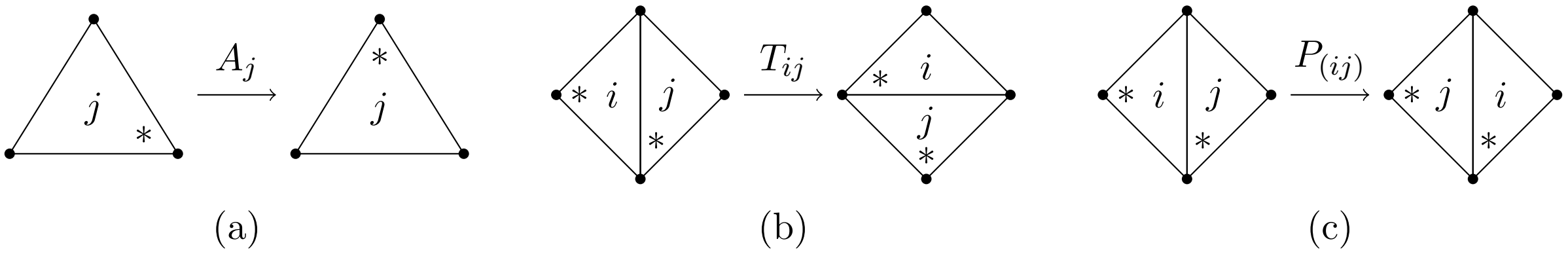
\begin{figure}[t]
\centering
\begin{tikzpicture}[x=0.85cm,y=0.85cm,line join=round]
\newcommand{\quadcoords}[1]{
  \coordinate (L) at (#1-1,0);
  \coordinate (B) at (#1,-1);
  \coordinate (R) at (#1+1,0);
  \coordinate (T) at (#1,1);
}
\newcommand{\quadvertices}{\foreach \v in {L,B,R,T} \node[vertex] at (\v) {};}
\coordinate (P) at (-1,-0.7); \coordinate (Q) at (1,-0.7); \coordinate (S) at (0,0.9);
\markedtriangle{Q}{S}{P}{j}{0.45cm}
\foreach \v in {P,Q,S} \node[vertex] at (\v) {};
\draw[move] (1.15,0)--node[above]{$A_j$}(2.25,0);
\coordinate (P) at (2.4,-0.7); \coordinate (Q) at (4.4,-0.7); \coordinate (S) at (3.4,0.9);
\markedtriangle{S}{P}{Q}{j}{0.45cm}
\foreach \v in {P,Q,S} \node[vertex] at (\v) {};
\node at (1.7,-1.6) {(a)};
\quadcoords{6.5}
\markedtriangle{L}{B}{T}{i}{0.33cm}
\markedtriangle{B}{R}{T}{j}{0.45cm}
\quadvertices
\draw[move] (7.65,0)--node[above]{$T_{ij}$}(8.75,0);
\quadcoords{9.9}
\markedtriangle{L}{R}{T}{i}{0.45cm}
\markedtriangle{B}{R}{L}{j}{0.33cm}
\quadvertices
\node at (8.2,-1.6) {(b)};
\quadcoords{13}
\markedtriangle{L}{B}{T}{i}{0.33cm}
\markedtriangle{B}{R}{T}{j}{0.45cm}
\quadvertices
\draw[move] (14.15,0)--node[above]{$P_{(ij)}$}(15.25,0);
\quadcoords{16.4}
\markedtriangle{L}{B}{T}{j}{0.33cm}
\markedtriangle{B}{R}{T}{i}{0.45cm}
\quadvertices
\node at (14.7,-1.6) {(c)};
\end{tikzpicture}
\caption{The elementary moves of the Ptolemy groupoid and the operators assigned to them, in the conventions of
\cite[\S4]{Kashaev}. An asterisk denotes the marked corner of a triangle. (a) The marked corner of triangle $j$ moves
counterclockwise. (b) The common edge of triangles $i$ and $j$ is flipped. The marked corners must be placed as shown on the left.
(c) Triangles $i$ and $j$ exchange their numbers. The remaining triangles are unchanged.}
\label{fig:moves}
\end{figure}

These gates arise from elementary changes of decorated triangulations in quantum Teichm\"uller theory \cite{Kashaev98,FC,Kashaev} and the
Teichm\"uller TQFT \cite{AK2,AK1,AK3,AN,AM,AK4,AK5,AK6}. The underlying combinatorial structure is the Ptolemy groupoid \cite{Penner}.
Kashaev's construction uses \emph{decorated} triangulations of a marked surface, that is, ideal triangulations in which the triangles are
numbered and one corner of each triangle is marked. In this paper, we use the term \emph{Ptolemy groupoid}
for the groupoid whose objects are decorated ideal triangulations up to isotopy fixing the boundary and the marked points,
and in which there is exactly one morphism between each ordered pair of objects.
All ideal triangulations of a given surface have the same number $m$ of triangles. Each triangle
carries one copy of $L^2(\RR)$, so the numbering identifies the tensor product of the $m$ factors with $L^2(\RR^m)$. The groupoid
is generated by three kinds of elementary moves; see Figure~\ref{fig:moves}. The gate $A_j$ implements a cyclic change of the marked corner
of triangle $j$. The gate $T_{ij}$ implements a diagonal flip when triangles $i$ and $j$ share an edge and their marked corners are in the
prescribed configuration. The operator $P_\sigma$ permutes the tensor factors according to a relabeling of the triangles. These
assignments define a projective representation of the Ptolemy groupoid \cite[\S4]{Kashaev}. The relation $A_j^3=I$, the pentagon
identity, and the symmetry and inversion relations \cite[equations (13)--(16)]{Kashaev} ensure that the operator associated with a
sequence of moves depends, up to a phase, only on its initial and final decorated triangulations.

Freedman, Larsen and Wang study the image of the braid group, viewed as the mapping class group of a punctured disk with boundary fixed
pointwise. In Kashaev's construction, one obtains a projective representation of the mapping class group of a marked surface by fixing a
decorated triangulation $\tau$ and assigning to each mapping class $f$ the operator associated with a sequence of moves from $\tau$ to
$f(\tau)$ \cite[\S4.2]{Kashaev}. In contrast, our density theorem concerns the full group $\Gamma_{b,m}$ generated by the unitary operators
assigned to the elementary moves of the Ptolemy groupoid, with the normalizations fixed below. We allow arbitrary products of these
operators, even when the corresponding moves cannot be performed in succession.

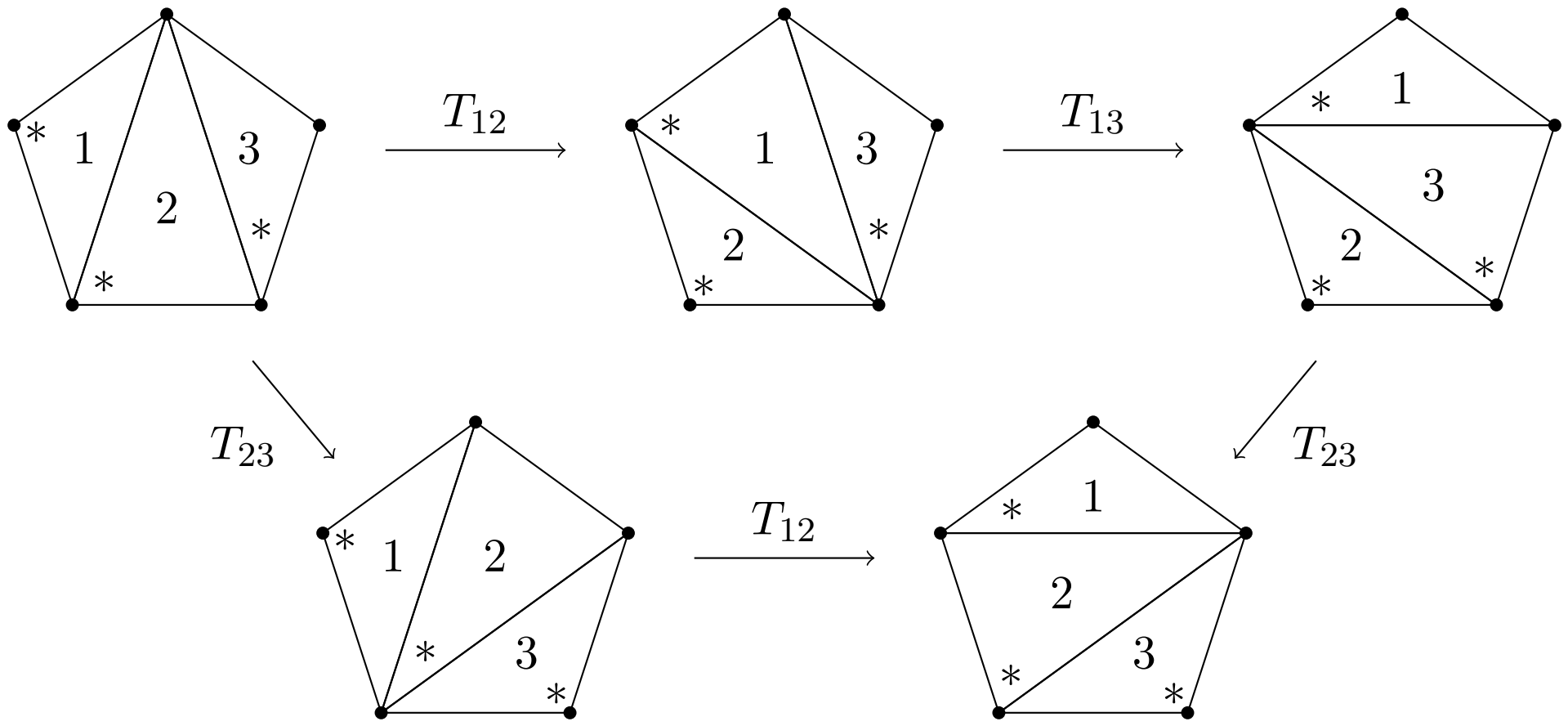
\begin{figure}[t]
\centering
\begin{tikzpicture}[line join=round]
\newcommand{\pentagon}[2]{
  \coordinate (N) at ($(#1,#2)+(90:1.3)$);
  \coordinate (W) at ($(#1,#2)+(162:1.3)$);
  \coordinate (C) at ($(#1,#2)+(234:1.3)$);
  \coordinate (D) at ($(#1,#2)+(306:1.3)$);
  \coordinate (E) at ($(#1,#2)+(18:1.3)$);
}
\pentagon{0.0}{0.0}
\markedtriangle{W}{C}{N}{1}{0.32cm}
\markedtriangle{C}{D}{N}{2}{0.39cm}
\markedtriangle{D}{E}{N}{3}{0.64cm}
\foreach \v in {N,W,C,D,E} \node[vertex] at (\v) {};
\pentagon{5.0}{0.0}
\markedtriangle{W}{D}{N}{1}{0.39cm}
\markedtriangle{C}{D}{W}{2}{0.32cm}
\markedtriangle{D}{E}{N}{3}{0.64cm}
\foreach \v in {N,W,C,D,E} \node[vertex] at (\v) {};
\pentagon{10.0}{0.0}
\markedtriangle{W}{E}{N}{1}{0.64cm}
\markedtriangle{C}{D}{W}{2}{0.32cm}
\markedtriangle{D}{E}{W}{3}{0.39cm}
\foreach \v in {N,W,C,D,E} \node[vertex] at (\v) {};
\pentagon{2.5}{-3.3}
\markedtriangle{W}{C}{N}{1}{0.32cm}
\markedtriangle{C}{E}{N}{2}{0.64cm}
\markedtriangle{D}{E}{C}{3}{0.32cm}
\foreach \v in {N,W,C,D,E} \node[vertex] at (\v) {};
\pentagon{7.5}{-3.3}
\markedtriangle{W}{E}{N}{1}{0.64cm}
\markedtriangle{C}{E}{W}{2}{0.39cm}
\markedtriangle{D}{E}{C}{3}{0.32cm}
\foreach \v in {N,W,C,D,E} \node[vertex] at (\v) {};
\draw[move] (1.7,0.2)--node[above]{$T_{12}$}(3.3,0.2);
\draw[move] (6.7,0.2)--node[above]{$T_{13}$}(8.3,0.2);
\draw[move] (0.65,-1.45)--node[below left]{$T_{23}$}(1.4,-2.35);
\draw[move] (9.35,-1.45)--node[below right]{$T_{23}$}(8.6,-2.35);
\draw[move] (4.2,-3.1)--node[above]{$T_{12}$}(5.8,-3.1);
\end{tikzpicture}
\caption{Five of the $5\cdot3^3\cdot3!=810$ decorated triangulations of a pentagon ($m=3$). The two sequences of flips have the same initial
and final triangulations. This corresponds to the pentagon identity $T_{12}T_{13}T_{23}=T_{23}T_{12}$ of
\cite[Figure~3 and equation~(14)]{Kashaev}, in which products are read from left to right along the arrows.
The flip $T_{13}$ is not admissible in the first triangulation, because triangles $1$ and $3$ do not share an edge.
On a polygon, the flip $T_{12}$ can never be performed twice in succession, but $T_{12}^2$ is an element of $\Gamma_{b,m}$.}
\label{fig:pentagon}
\end{figure}

To see the distinction, consider an $(m+2)$-gon; Figure~\ref{fig:pentagon} shows the case $m=3$. It has only finitely many decorated triangulations, so its Ptolemy groupoid has
finite projective image. Yet every gate in our generating set is assigned to some elementary move on this polygon. Indeed, each
triangulation has $m$ triangles, and we can give two adjacent triangles any distinct labels $i,j$ and choose their marked corners so that
the flip represented by $T_{ij}$ is admissible. Thus the group generated by this finite projective image is precisely the image of
$\Gamma_{b,m}$ in the projective unitary group.

Our setting also differs from the usual one for continuous-variable universality. Lloyd and Braunstein \cite{LB} construct polynomial
Hamiltonian transformations from continuously adjustable linear and quadratic operations together with a nonlinear Hamiltonian. Here, for
fixed $b$ and $m$, only finitely many specified gates and their inverses are available. We obtain the continuous one-parameter groups used
in the proof as strong limits of words in these gates. The proof is qualitative and gives no efficient bound on the word length.

The pentagon identity plays a central role in the groupoid representation, but the proof of density does not use it; see
Remark~\ref{rem:general}. In finite dimensions, the pentagon identity and related identities underlie the Turaev--Viro codes, in which local changes of
triangulation implement gates \cite{KKR}. We expect the identities satisfied by the Andersen--Kashaev gates to play a similar role in
topological error correction for continuous-variable systems. We do not pursue this question here.

\subsection{Notation and conventions}
We use inner products that are conjugate-linear in the first variable and linear in the second; on $L^2(\RR^m)$,
$\langle f,h\rangle=\int_{\RR^m}\overline{f(x)}h(x)\,dx$. Thus $|v\rangle\langle w|$ denotes the operator
$\xi\mapsto v\langle w,\xi\rangle$. For unitaries $U,V$ we write $[U,V]_{\rm grp}=UVU^{-1}V^{-1}$ for the group commutator; plain brackets
$[X,Y]=XY-YX$ are additive commutators. Let $\cH_m=L^2(\RR^m)$, with the usual self-adjoint position and momentum operators
\[
q_j\psi(x)=x_j\psi(x),\qquad p_j\psi(x)=\frac{1}{2\pi i}\frac{\partial\psi}{\partial x_j}(x),\qquad [p_j,q_k]=\frac{\delta_{jk}}{2\pi i}.
\]
The commutator identity is understood on Schwartz space. We define the Fourier transform as
\[
(\cF\psi)(\xi)=\int_\RR e^{-2\pi ix\xi}\psi(x)\,dx,\qquad \cF p\cF^{-1}=q,\qquad \cF q\cF^{-1}=-p.
\]
Write $\Phi=\Phi_b$ for Faddeev's quantum dilogarithm \cite{Faddeev}, determined by
\[
\Phi_b(z)=\exp\left(\int_{\RR+i0}\frac{e^{-2izw}}{4\sinh(bw)\sinh(w/b)}\,\frac{dw}{w}\right)\qquad(|\Ima z|<\Ima c_b),
\]
where the contour passes above the origin. Write $\Psi=\Phi^{-1}$ and set
\begin{equation}\label{eq:consts}
c_b=\frac{i}{2}(b+b^{-1}),\quad d_b=\Phi_b(0)=e^{i\pi(b^2+b^{-2})/24},\quad c=e^{-i\pi/12},\quad \zeta=c^2d_b^{-2}=e^{i\pi c_b^2/3}.
\end{equation}
For $b>0$, both $\Phi$ and $\Psi$ have modulus one on the real axis. Define the Andersen--Kashaev gates by
\begin{align}
T_{ij}&=e^{2\pi ip_iq_j}\Psi(q_i+p_j-q_j),\label{eq:T}\\
A_j&=e^{-i\pi/3}e^{3\pi iq_j^2}e^{\pi i(p_j+q_j)^2}=c\,e^{i\pi q_j^2}\cF_j^{-1},\label{eq:A}\\
\Gamma_{b,m}&=\langle T_{ij},A_j,P_\sigma:\ i\neq j,\ 1\le i,j\le m,\ \sigma\in S_m\rangle.\label{eq:Gamma}
\end{align}
Here $P_\sigma$ permutes the tensor factors. The elements of $\Gamma_{b,m}$ are the finite products of the displayed
generators and their inverses. We call elements of $\Gamma_{b,m}$ \emph{words in the gates}, or simply \emph{words}. The two formulas for $A_j$ agree by the Fresnel formula $e^{i\pi q^2}e^{i\pi p^2}e^{i\pi q^2}=e^{i\pi/4}\cF^{-1}$. 
The operator $A$ satisfies the identities
\begin{equation}\label{eq:A3}
A^3=I,\qquad AqA^{-1}=p-q,\qquad ApA^{-1}=-q.
\end{equation}
With these normalizations, $A_j$ and $T_{ij}$ are the operators of \cite[equations~(21) and~(22)]{Kashaev}, and
$\zeta=e^{i\pi c_b^2/3}$ is the constant denoted by $\zeta$ there. The scalar prefactor of $A$ matters for the exact word identities below, because a scalar
multiple of a word need not be a word. In Remark~\ref{rem:prefactor} we show that density holds for every prefactor of modulus one.\footnote{There are exactly three prefactors for which $A^3=I$. They differ by cube roots of unity and
correspond to the three constants $c$ with $c^3=e^{-i\pi/4}$. All statements and proofs below use only this property of $c$,
with $\zeta=c^2d_b^{-2}$, and therefore hold for each of the three choices. If $c$ is replaced by $\omega c$ with $\omega^3=1$, the first
formula in \eqref{eq:A} acquires the factor $\omega$, and the expression $e^{i\pi c_b^2/3}$ for $\zeta$ the factor $\omega^2$.}

All spectral functions and exponentials below refer to the standard self-adjoint realizations. Identities between the bounded
gates are operator identities on the entire Hilbert space.

For a set $\cS$ of bounded operators, its commutant is
\[
\cS'=\{X\in\cB(\cH_m):XS=SX\text{ for every }S\in\cS\},
\]
where $\cB(\cH_m)$ denotes all bounded linear operators on $\cH_m$. Define
\[
\cA_{b,m}=\spn_\CC\Gamma_{b,m},\qquad \cM_{b,m}=\Gamma_{b,m}''=\overline{\cA_{b,m}}.
\]
Here and for the rest of the paper the closure refers to strong operator convergence, meaning convergence on each vector of
$\cH_m$. The last equality is the bicommutant theorem, applied to the unital $*$-algebra $\cA_{b,m}$. We call $\Gamma_{b,m}$
\emph{algebraically universal} if $\cM_{b,m}=\cB(\cH_m)$, and \emph{strongly universal} if it is dense in $U(\cH_m)$ in the strong
operator topology.

Algebraic universality is equivalent to $\Gamma_{b,m}'=\CC I$, and hence to irreducibility. Indeed, a closed subspace invariant
under a unitary group is reducing because the group contains inverses; its orthogonal projection lies in the commutant.
Conversely, a nonscalar element of a von Neumann algebra has a nonscalar self-adjoint real or imaginary part, and that self-adjoint
operator has a nontrivial spectral projection. Thus a nonscalar commutant produces a nontrivial closed invariant subspace.

\subsection{Main results}

\begin{thm}\label{thm:irred}
For every $b>0$ and every integer $m\ge2$,
\begin{equation}\label{eq:irred}
\Gamma_{b,m}'=\CC I,\qquad \cM_{b,m}=\cB(L^2(\RR^m)).
\end{equation}
Thus $\Gamma_{b,m}$ acts irreducibly on $\cH_m$ and is algebraically universal.
\end{thm}

\begin{thm}[Strong universality without linear combinations]\label{thm:strong}
For every real $b>0$ and every integer $m\ge2$,
\begin{equation}\label{eq:strong}
\overline{\Gamma_{b,m}}_{\,U(\cH_m)}=U(\cH_m).
\end{equation}
Equivalently, for every $U\in U(\cH_m)$, every finite-rank orthogonal projection $P$, and every $\varepsilon>0$, there is one
word $W\in\Gamma_{b,m}$ such that
\[
\|(W-U)P\|<\varepsilon.
\]
\end{thm}

\begin{rem}[The topology and the closure in Theorem~\ref{thm:strong}]\label{rem:topology}
We consider three topologies on $\cB(\cH_m)$: the weak operator topology, the strong operator topology and the norm topology.
The closure in \eqref{eq:strong} is taken in the strong operator topology inside $U(\cH_m)$, because the unitary group is not strongly closed in
$\cB(\cH_m)$. A strong limit of unitaries is an isometry, but it need not be unitary. For example, for an orthonormal basis
$(e_j)_{j\ge1}$, the unitaries that permute $e_1,\dots,e_n$ cyclically and fix the remaining basis vectors converge strongly,
as $n\to\infty$, to the unilateral shift $e_j\mapsto e_{j+1}$. So \eqref{eq:strong} says that every unitary is a strong limit
of elements of $\Gamma_{b,m}$, and this is why each strong limit of unitaries that the proof uses to produce a new element of
the closure is checked to be unitary.

On the unitary group the weak operator topology gives nothing new. For unitaries $U,V$ and $\psi\in\cH_m$,
\[
\|(V-U)\psi\|^2=2\|\psi\|^2-2\,\mathrm{Re}\,\langle U\psi,V\psi\rangle .
\]
So unitaries that converge weakly to a unitary converge to it strongly, and the weak and the strong operator topology coincide
on $U(\cH_m)$.

Operator-norm density, in contrast, is impossible for a countable set of unitaries, and in particular for the finitely
generated group
$\Gamma_{b,m}$. Indeed, $\|e^{2\pi itq_1}-e^{2\pi isq_1}\|=\sup_{x\in\RR}|e^{2\pi i(t-s)x}-1|=2$ for real $t\neq s$. So the open
balls of radius $1$ around the unitaries $e^{2\pi itq_1}$, $t\in\RR$, are pairwise disjoint, and a norm-dense subset of
$U(\cH_m)$ meets each of them and is therefore uncountable.
\end{rem}

\begin{rem}[Strong topology and bounded energy]
The strong operator topology is also the natural one for continuous-variable systems: on the unitary group it is the topology
of uniform convergence, in the norm of $\cH_m$, on the sets of unit vectors of bounded energy. To make this precise, let
$N=\sum_{j=1}^m(p_j^2+q_j^2)$, whose smallest eigenvalue is $E_0=m/(2\pi)$. For $E\ge E_0$ let $\Sigma_E$ be the set of unit
vectors $\psi$ in the form domain of $N$ with $\|N^{1/2}\psi\|^2\le E$. Then Theorem~\ref{thm:strong} is equivalent
to the following statement: for every $U\in U(\cH_m)$, every $E\ge E_0$ and every $\varepsilon>0$ there is a word
$W\in\Gamma_{b,m}$ with
\begin{equation}\label{eq:energy}
\sup_{\psi\in\Sigma_E}\|(W-U)\psi\|<\varepsilon .
\end{equation}
To see this, for $\Lambda>0$ let $P_\Lambda$ be the spectral projection of $N$ for the interval $[0,\Lambda]$. It has finite rank because $N$ has
compact resolvent, and $\|(I-P_\Lambda)\psi\|^2\le E/\Lambda$ for $\psi\in\Sigma_E$. Hence
$\|(W-U)\psi\|\le\|(W-U)P_\Lambda\|+2\sqrt{E/\Lambda}$ for $\psi\in\Sigma_E$, and the theorem, applied to $P_\Lambda$ with
$\Lambda$ large, gives \eqref{eq:energy}. Conversely, given a finite-rank projection $P\neq0$, approximate an orthonormal basis of its
range by unit vectors in the form domain of $N$, and apply \eqref{eq:energy} with $E$ the largest of their energies. Approximation
in operator norm would be the case $E=\infty$. Note that \eqref{eq:energy} compares vectors, not rays, so it also controls the
scalar phase of $W$.
\end{rem}

The restriction $m\ge2$ is sharp for this gate set. For $m=1$ there is no two-mode gate or nontrivial permutation, so the group is
generated by $A$ alone and is finite because $A^3=I$.

Theorem~\ref{thm:irred} is also an immediate consequence of Theorem~\ref{thm:strong}: the commutant of a set of operators equals
that of its strong closure, and $U(\cH_m)'=\CC I$. Section~\ref{sec:irred} gives an independent proof.

\subsection{Plan of the proof}
The proof of Theorem~\ref{thm:strong} is given first, in Sections~\ref{sec:words}--\ref{sec:global}.
Section~\ref{sec:words} extracts dressed reflections and an exact quadratic word from the gates. Section~\ref{sec:prelim}
supplies the connected-span rank-one argument, bounded Lie operations, and the phase estimates needed for the construction.
Controlled translations, third finite differences and a sign-selecting limit in Section~\ref{sec:ctrl} produce a localized
one-mode phase. Section~\ref{sec:local} uses broad Gaussian shears and double commutators to produce finite-rank rotations;
breaking their real structure, and spreading along the orbit of a Gaussian phase, then yields all one-mode unitaries. The packet
encoding argument of Section~\ref{sec:global} completes the passage to several modes. This proof uses neither
Theorem~\ref{thm:irred} nor the results of Section~\ref{sec:conseq}. Linear combinations occur only in the analysis of bounded
generators, whose exponentials are obtained by products and limits of available unitaries.

Section~\ref{sec:irred} gives the independent proof of Theorem~\ref{thm:irred}. The joint functional calculus of three dressed
quadratic phases recovers the even multiplication algebra. Its commutant has a multiplication component and a
simultaneous-reflection component; the localized kernel of the conjugated $A$-gate forces the former to be constant and the latter
to vanish. Section~\ref{sec:conseq} records further consequences of Theorem~\ref{thm:strong}: approximation by convex combinations
of words, primitivity, and the absence of projective antiunitary symmetries.

\section{Quantum-dilogarithm identities used in the proof}\label{sec:qdl}

For clarity, we state the standard special-function identities, with their conventions. The Faddeev quantum dilogarithm $\Phi_b$
extends to a meromorphic function on $\CC$, denoted by the same symbol, and satisfies
\begin{align}
\Phi(z)\Phi(-z)&=d_b^2e^{i\pi z^2},\label{eq:inv}\\
\Phi(z-ib^{\pm1}/2)&=(1+e^{2\pi b^{\pm1}z})\Phi(z+ib^{\pm1}/2),\label{eq:shift}\\
\overline{\Phi(z)}&=\Phi(\bar z)^{-1}.\label{eq:unit}
\end{align}
Its zeros are $-c_b-imb-inb^{-1}$ and its poles are $c_b+imb+inb^{-1}$, for nonnegative integers $m,n$. The operator pentagon
identity is
\begin{equation}\label{eq:pent}
\Phi(p)\Phi(q)=\Phi(q)\Phi(p+q)\Phi(p).
\end{equation}
These statements, in the normalization above, are recorded in \cite[\S2]{Kashaev},
where \eqref{eq:inv}--\eqref{eq:pent} are equations (5)--(8), and in the appendix of \cite{AK5} on Faddeev's quantum
dilogarithm.

We shall use just one Fourier transformation identity. Put
\[
\zeta_o=e^{i\pi(1-4c_b^2)/12}=d_b^2e^{i\pi/4}.
\]
Then the distributional Fourier transform of the bounded function $\Psi$ is
\begin{equation}\label{eq:FTPsi}
\widehat\Psi(s)=\int_\RR e^{-2\pi ist}\Psi(t)\,dt=\zeta_o^{-1}\frac{e^{i\pi s^2}}{\Phi(s-c_b+i0)}.
\end{equation}
Here $1/\Phi(s-c_b+i0)$ is the distributional boundary value of $1/\Phi(s-c_b)$ from the upper half-plane in $s$; the shift is not applied to the factor $e^{i\pi s^2}$. The
only real singularity of the right side is at $s=0$. Away from zero it is
an ordinary smooth function. Formula \eqref{eq:FTPsi} is the $w=-s$ form of \cite[Appendix~A, equation~(69)]{AK5} in the first arXiv version of that
preprint; in version~2 (2026) it is equation~(173) of Appendix~B. The Fourier
transform on the left is unambiguously defined as a tempered distribution, equivalently by inserting $e^{-\epsilon t^2}$ and letting
$\epsilon\downarrow0$. We never multiply the singular boundary value by an arbitrary measurable function: all kernel comparisons
below are localized away from its singular line.

\begin{lem}\label{lem:modulus}
For real $s\neq0$,
\begin{equation}\label{eq:mod}
|\Phi(s-c_b)|^2=(1-e^{2\pi bs})(1-e^{2\pi b^{-1}s})>0.
\end{equation}
Consequently, with $Q=b+b^{-1}>0$,
\begin{equation}\label{eq:modasym}
|\Phi(-s-c_b)|=e^{-\pi Qs}|\Phi(s-c_b)|.
\end{equation}
\end{lem}

\begin{proof}
Apply \eqref{eq:shift} first at $z=s-i/(2b)$ with the $b$ shift, and then at $z=s+ib/2$ with the $b^{-1}$ shift. The result is
\[
\frac{\Phi(s-c_b)}{\Phi(s+c_b)}=(1-e^{2\pi bs})(1-e^{2\pi b^{-1}s}).
\]
By \eqref{eq:unit}, the left side is $|\Phi(s-c_b)|^2$. Both factors on the right have the same sign. Replacing $s$ by $-s$ gives
\eqref{eq:modasym}.
\end{proof}

\begin{rem}[What the density proof uses about $\Phi_b$]\label{rem:general}
The proof of Theorem~\ref{thm:strong} in Sections~\ref{sec:words}--\ref{sec:global} uses about $\Phi_b$ only the following
facts: $\Phi_b=e^{i\phi}$ is unimodular on $\RR$ with a real-analytic phase; the inversion relation \eqref{eq:inv}; the
exponential decay of $\phi$ at $-\infty$; and the strict monotonicity of $\phi$ (Lemma~\ref{lem:phase}). The shift relation
\eqref{eq:shift}, the pentagon identity \eqref{eq:pent}, the Fourier transform \eqref{eq:FTPsi} and Lemma~\ref{lem:modulus}
enter only the independent proof of irreducibility in Section~\ref{sec:irred}, and the bounds on the derivatives of $\phi$
and the positivity of $\phi'$, $\phi''$ and $\phi'''$ in Lemma~\ref{lem:phase} only serve to prove that $\phi$ is strictly
increasing. In particular the pentagon identity, which expresses the
$2$--$3$ Pachner move and makes $T$ the building block of a TQFT, is not used in the density proof:
universality follows from the shape of
$\phi$ alone. The proof applies to the gates
\[
\widetilde T_{ij}=e^{2\pi ip_iq_j}\,\widetilde\Phi(q_i+p_j-q_j)^{-1},\qquad A_j,\qquad P_\sigma
\]
for every unimodular $\widetilde\Phi=e^{i\tilde\phi}$ on $\RR$ such that $\tilde\phi$ is real-analytic and strictly
increasing, $\tilde\phi(x)=O(e^{\rho x})$ as $x\to-\infty$ for some $\rho>0$, and
$\tilde\phi(x)+\tilde\phi(-x)=\pi x^2+2\tilde\phi(0)$; equivalently, $\tilde\phi(x)=\frac\pi2x^2+\tilde\phi(0)+\eta(x)$
with $\eta$ odd and real-analytic, $\frac\pi2x^2+\eta(x)$ strictly increasing, and $\eta(x)+\frac\pi2x^2+\tilde\phi(0)\to0$
exponentially as $x\to-\infty$. One replaces $d_b$ by $\tilde d=e^{i\tilde\phi(0)}$ throughout, Lemma~\ref{lem:phase} by
these assumptions, and the decay rates in Proposition~\ref{prop:w} by the given $\rho$. No bound on the derivatives of
$\tilde\phi$ is needed: the formula for $H_j$ in Section~\ref{sec:quadword} is not used. The value of
$\tilde\phi(0)$ enters only the ranges of the phase of $w$ in Proposition~\ref{prop:w} and the condition
$\tilde\phi(0)\le\pi$ of Remark~\ref{rem:injective}.
\end{rem}

\section{Exact word identities}\label{sec:words}

\subsection{Dressed reflections from words in the gates}
Work now on $\cH_2$. Write $P=P_{(12)}$, so that $T_{21}=PT_{12}P$, and define
\[
D_j=\Phi(q_j),\qquad D=D_1D_2.
\]
These operators are used as changes of coordinates; we do not assume that $D_j$ or $D$ belongs to $\Gamma_{b,2}$ or to the algebra $\cM_{b,2}$. Let
\begin{equation}\label{eq:R}
(R_1\psi)(x,y)=\psi(-x-y,y),\qquad R_2=PR_1P.
\end{equation}
The transformations preserve Lebesgue measure and square to the identity.

\begin{lem}\label{lem:refl}
The operators
\begin{align}
S_1&=\zeta^{-1}A_2^{-1}A_1T_{21}A_1T_{12}A_2=D_1R_1D_1^{-1}=DR_1D^{-1},\label{eq:S1}\\
S_2&=PS_1P=DR_2D^{-1}\label{eq:S2}
\end{align}
belong to $\Gamma_{b,2}$. More precisely, the word $U=A_2^{-1}A_1T_{21}A_1T_{12}A_2=\zeta S_1$ satisfies
\begin{equation}\label{eq:zeta}
(UP)^3U^{-2}=\zeta I,
\end{equation}
so that $\zeta I\in\Gamma_{b,2}$ and $S_1,S_2\in\Gamma_{b,2}$.
\end{lem}

\begin{proof}
All identities in this proof are identities between bounded operators. They follow from the Weyl relations and from the rule
$Vf(L)V^{-1}=f(VLV^{-1})$, valid for a unitary $V$, a self-adjoint operator $L$ and a bounded Borel function $f$. Put
$K=q_2-p_2$. This operator acts on the second mode only, and $T_{12}=e^{2\pi ip_1q_2}\Psi(q_1-K)$. We claim that
\begin{align*}
A_1e^{2\pi ip_1q_2}&=e^{-2\pi iq_1q_2}A_1, & \Psi(q_2+p_1-q_1)\,e^{-2\pi iq_1q_2}&=e^{-2\pi iq_1q_2}\,\Psi(p_1-q_1),\\
\Psi(p_1-q_1)A_1&=A_1\Psi(q_1), & e^{2\pi ip_2q_1}e^{-2\pi iq_1q_2}&=e^{-2\pi iq_1K}e^{-i\pi q_1^2}.
\end{align*}
The two identities on the left follow from $ApA^{-1}=-q$ and $A^{-1}(p-q)A=q$, see \eqref{eq:A3}. The first identity on the
right holds because conjugation by $e^{2\pi iq_1q_2}$ sends $p_1$ to $p_1-q_2$. The second one is the Weyl relation
$e^{2\pi ixp_2}e^{-2\pi ixq_2}=e^{-2\pi ixK}e^{-i\pi x^2}$ for real $x$, applied in the spectral representation of $q_1$.
Using these identities one after the other, we obtain
\begin{align*}
T_{21}A_1T_{12}&=e^{2\pi ip_2q_1}\Psi(q_2+p_1-q_1)\,A_1e^{2\pi ip_1q_2}\,\Psi(q_1-K)\\
&=e^{2\pi ip_2q_1}e^{-2\pi iq_1q_2}\,\Psi(p_1-q_1)A_1\,\Psi(q_1-K)\\
&=e^{-2\pi iq_1K}e^{-i\pi q_1^2}A_1\Psi(q_1)\Psi(q_1-K)\\
&=c\,e^{-2\pi iq_1K}\cF_1^{-1}\Psi(q_1)\Psi(q_1-K).
\end{align*}
Now multiply by $A_1=c\,e^{i\pi q_1^2}\cF_1^{-1}$ on the left. Let $\Pi_1=\cF_1^{-2}$ be the parity in the first variable,
$(\Pi_1\psi)(x,y)=\psi(-x,y)$. Since $\cF^{-1}q\cF=p$, and since conjugation by $e^{-2\pi ip_1K}$ sends $q_1$ to $q_1-K$,
\begin{align*}
A_1T_{21}A_1T_{12}&=c^2e^{i\pi q_1^2}\,e^{-2\pi ip_1K}\,\Pi_1\,\Psi(q_1)\Psi(q_1-K)\\
&=c^2e^{i\pi q_1^2}\,e^{-2\pi ip_1K}\,\Psi(-q_1)\Psi(-q_1-K)\,\Pi_1\\
&=c^2e^{i\pi q_1^2}\Psi(-q_1)\,\Psi(K-q_1)\,e^{-2\pi ip_1K}\Pi_1.
\end{align*}
By the inversion relation \eqref{eq:inv}, $c^2e^{i\pi q_1^2}\Psi(-q_1)=\zeta\,\Phi(q_1)$. Moreover,
$\Psi(K-q_1)\,e^{-2\pi ip_1K}\Pi_1=e^{-2\pi ip_1K}\,\Psi(-q_1)\,\Pi_1=e^{-2\pi ip_1K}\Pi_1\,\Phi(q_1)^{-1}$. Hence
\begin{equation}\label{eq:AW}
A_1T_{21}A_1T_{12}=\zeta\,D_1\,e^{-2\pi ip_1K}\Pi_1\,D_1^{-1}.
\end{equation}
Finally conjugate \eqref{eq:AW} by $A_2^{-1}$. The operator $A_2$ commutes with $D_1$, $p_1$ and $\Pi_1$, and
$A_2^{-1}KA_2=-q_2$ by \eqref{eq:A3}.
Thus
\[
U=A_2^{-1}A_1T_{21}A_1T_{12}A_2=\zeta\,D_1\,e^{2\pi ip_1q_2}\Pi_1\,D_1^{-1}.
\]
Since $(e^{2\pi ip_1q_2}h)(x,y)=h(x+y,y)$, the operator $e^{2\pi ip_1q_2}\Pi_1$ is $R_1$, so that $\zeta^{-1}U=D_1R_1D_1^{-1}$.
As $R_1$ leaves $y$ fixed, it commutes with $D_2$, giving the equality with $DR_1D^{-1}$ in \eqref{eq:S1}. Conjugation by
$P$ gives \eqref{eq:S2}.

It remains to prove \eqref{eq:zeta}. First, $S_1^2=I$ because $R_1^2=I$. Next, $P$ commutes with $D=\Phi(q_1)\Phi(q_2)$, and
$(R_1P\psi)(x,y)=\psi(y,-x-y)$. So $R_1P$ is the substitution operator of the linear map $(x,y)\mapsto(y,-x-y)$, which has
order three. Hence $(S_1P)^3=D(R_1P)^3D^{-1}=I$, and
\[
(UP)^3U^{-2}=\zeta^3(S_1P)^3\,\zeta^{-2}S_1^{-2}=\zeta I.
\]
The left side is a word. Thus $\zeta I\in\Gamma_{b,2}$, and $S_1=\zeta^{-1}U$ and $S_2=PS_1P$ belong to $\Gamma_{b,2}$ as well.
\end{proof}

\begin{rem}
The word $U=\zeta S_1$ satisfies $U^2=\zeta^2I$, and the definition of $S_1$ removes this scalar phase. By
\eqref{eq:zeta} the scalar $\zeta I$ is itself a word. So this rephasing does not leave $\Gamma_{b,2}$ and introduces
no additional control parameter.
\end{rem}

\subsection{An exact quadratic word}\label{sec:quadword}
Let
\[
H_j=D_jp_jD_j^{-1}.
\]
These are self-adjoint operators by unitary conjugation, and $H_1,H_2$ strongly commute. If $\Phi=e^{i\phi}$ on $\RR$ with a
smooth real phase $\phi$, then
\[
H_j=p_j-\frac{\phi'(q_j)}{2\pi}
\]
on smooth compactly supported functions. This formula only serves as orientation; it is not used below.

\begin{prop}\label{prop:quad}
The length-thirty word satisfies the exact identity
\begin{equation}\label{eq:quadword}
(A_1T_{21}A_1T_{12}A_2)^6=\zeta^6e^{6\pi iH_1^2}.
\end{equation}
Consequently, $\Gamma_{b,2}$, and hence $\cM_{b,2}$, contains the three commuting unitaries
\begin{equation}\label{eq:threephases}
e^{6\pi iH_1^2},\qquad e^{6\pi iH_2^2},\qquad e^{6\pi i(H_2-H_1)^2}.
\end{equation}
\end{prop}

\begin{proof}
First we compute an auxiliary product of Gaussian operators exactly; we do not claim that it is a word:
\begin{equation}\label{eq:R1A2}
(R_1A_2)^6=e^{6\pi ip_1^2}.
\end{equation}
Apply the Fourier transform only in $x$, and denote its variable by $k$. In this representation,
\[
(R_1h)(k,y)=e^{2\pi iky}h(-k,y).
\]
Let $Z_k=e^{2\pi ikq_2}$ and let $J$ reflect $k$. Then $R_1A_2=Z_kA_2J$, $JA_2=A_2J$, and $JZ_kJ=Z_{-k}$. Using $A_2^3=I$, the
sixth power is the ordered product of six Weyl operators whose linear forms, after the common factor $k$, are
\begin{equation}\label{eq:forms}
q_2,\quad q_2-p_2,\quad -p_2,\quad -q_2,\quad p_2-q_2,\quad p_2.
\end{equation}
For $\ell_j=a_jq_2+b_jp_2$, the Weyl relation gives
\[
\prod_{j=1}^6e^{2\pi ik\ell_j}=\exp\Bigl(-\pi ik^2\sum_{r<s}(a_rb_s-b_ra_s)\Bigr)e^{2\pi ik\sum_j\ell_j}.
\]
The forms in \eqref{eq:forms} sum to zero, and their displayed symplectic sum is $-6$. Hence the product is $e^{6\pi ik^2}$,
proving \eqref{eq:R1A2}, including its scalar phase.

Because $A_2$ commutes with $D_1$, Lemma~\ref{lem:refl} now yields
\[
(S_1A_2)^6=D_1(R_1A_2)^6D_1^{-1}=e^{6\pi iH_1^2}.
\]
If $C=A_1T_{21}A_1T_{12}$, then $S_1A_2=\zeta^{-1}A_2^{-1}(CA_2)A_2$. The operator $e^{6\pi iH_1^2}$ acts only on the first mode
and therefore commutes with $A_2$. This proves \eqref{eq:quadword}. Since $\zeta I\in\Gamma_{b,2}$ by
Lemma~\ref{lem:refl}, also $e^{6\pi iH_1^2}\in\Gamma_{b,2}$.

The swap gives the second unitary in \eqref{eq:threephases}. Moreover,
\[
R_1p_2R_1^{-1}=p_2-p_1,
\]
so conjugating that second unitary by $S_1=DR_1D^{-1}\in\Gamma_{b,2}$ gives the third. Their commutativity follows by conjugating all three by
$D^{-1}$.
\end{proof}

\section{Rank-one control and analytic preliminaries}\label{sec:prelim}

\subsection{A connected-span criterion}
Let $\cH$ be a separable complex Hilbert space. For a subgroup $\Gamma\le U(\cH)$ write $G$ for its closure in the strong operator
topology \emph{relative to} $U(\cH)$. Throughout, a subgroup of $U(\cH)$ is called \emph{strongly closed} if it is closed in $U(\cH)$
in this sense. The closure $G$ is a group: if unitaries $U_n$ converge strongly to a unitary $U$, then
$\|(U_n^*-U^*)\xi\|=\|(U-U_n)U^*\xi\|\to0$, and multiplication is strongly continuous on uniformly bounded sets. For a unit vector
$\psi$, put $P_\psi=|\psi\rangle\langle\psi|$.

\begin{lem}[Bounded generators in a strong closure]\label{lem:lie}
Let $G\le U(\cH)$ be strongly closed relative to the unitary group, and put
\[
\mathfrak l(G)=\{X\in\cB(\cH):X^*=-X,\ e^{tX}\in G\text{ for every }t\in\RR\}.
\]
This is a real Lie algebra, invariant under conjugation by $G$, and it is closed under norm limits.
\end{lem}

\begin{proof}
Conjugation and real rescaling are immediate. For bounded skew-adjoint operators $X,Y$ the product formulas
\[
e^{t(X+Y)}=\lim_{n\to\infty}(e^{tX/n}e^{tY/n})^n
\]
and, for $t\ge0$,
\[
e^{t[X,Y]}=\lim_{n\to\infty}\Bigl(e^{\sqrt{t/n}X}e^{\sqrt{t/n}Y}e^{-\sqrt{t/n}X}e^{-\sqrt{t/n}Y}\Bigr)^n
\]
hold in operator norm. Indeed, one factor is $I+\frac tn(X+Y)+O(n^{-2})$ in the first formula and $I+\frac tn[X,Y]+O(n^{-3/2})$ in the
second. It differs from $e^{t(X+Y)/n}$ or $e^{t[X,Y]/n}$ by a term of the same order, and telescoping the $n$th powers of these unitaries
gives the errors $O(n^{-1})$ and $O(n^{-1/2})$. Negative commutator times follow by interchanging $X$ and $Y$. This gives sums and commutators. If $X_n\to X$ in norm, then $X$ is skew-adjoint and
$e^{tX_n}\to e^{tX}$ in norm for every $t$, so closedness of $G$ gives the last assertion.
\end{proof}

We call the elements of $\mathfrak l(G)$ \emph{generators}. For $x,y\in\cH$ and $\lambda\in\CC$ put
\[
\Lambda_{x,y}(\lambda)=\lambda|x\rangle\langle y|-\bar\lambda|y\rangle\langle x|.
\]
This operator is skew-adjoint and real linear in $\lambda$, and
\[
\Lambda_{y,x}(\lambda)=\Lambda_{x,y}(-\bar\lambda),\qquad \Lambda_{\mu x,y}(\lambda)=\Lambda_{x,y}(\lambda\mu),\qquad
\Lambda_{x,x}(i)=2i|x\rangle\langle x|.
\]
If $\|y\|=1$, multiplying out gives
\begin{equation}\label{eq:bracket}
[\Lambda_{x,y}(\lambda),\Lambda_{y,z}(\mu)]=\Lambda_{x,z}(\lambda\mu)-\Lambda_{x,y}(\lambda\bar\mu\langle y,z\rangle)
-\Lambda_{y,z}(\bar\lambda\mu\langle x,y\rangle)-\Lambda_{y,y}(\lambda\mu\langle z,x\rangle).
\end{equation}

\begin{lem}[From rank-one phases to unitaries]\label{lem:steps}
Let $G\le U(\cH)$ be strongly closed and let $\cK\subseteq\cH$ be a linear subspace such that $e^{itP_v}\in G$ for every unit vector
$v\in\cK$ and every $t\in\RR$. Then $G$ contains every unitary $U$ on $\cH$ with $(U-I)\cH\subseteq\cK$.
\end{lem}

\begin{proof}
Let $\psi_1,\dots,\psi_n\in\cH$. We construct a product $W$ of operators $e^{itP_v}$, $v\in\cK$, with $W\psi_j=U\psi_j$ for all $j$. Since
$G$ is strongly closed, this proves the lemma. Suppose that such a product $W$ satisfies $W\psi_j=U\psi_j$ for $j<k$. Put
\[
a=W\psi_k,\qquad b=U\psi_k,\qquad u=a-b=(W-I)\psi_k-(U-I)\psi_k\in\cK.
\]
Then $\|a\|=\|b\|$, and $\langle u,U\psi_j\rangle=\langle W\psi_k,W\psi_j\rangle-\langle U\psi_k,U\psi_j\rangle=0$ for $j<k$. If $u=0$,
keep $W$. Otherwise $2\,\mathrm{Re}\,\langle u,a\rangle=\|u\|^2>0$, and we put
\[
S=I-\frac{|u\rangle\langle u|}{\langle u,a\rangle}.
\]
Then $Sa=b$ and $SU\psi_j=U\psi_j$ for $j<k$. On $\CC u$ the operator $S$ is multiplication by
$1-\|u\|^2/\langle u,a\rangle=-\overline{\langle u,a\rangle}/\langle u,a\rangle$, which has modulus one. Hence $S=e^{itP_v}$ for $v=u/\|u\|$
and some $t\in\RR$, and $SW\psi_j=U\psi_j$ for $j\le k$.
\end{proof}

\begin{lem}[Connected spans]\label{lem:span}
Let $G\le U(\cH)$ be strongly closed relative to $U(\cH)$, and let $\cV$ be a set of unit vectors such that
\begin{enumerate}
\item[(i)] $e^{itP_v}\in G$ for every $v\in\cV$ and every $t\in\RR$;
\item[(ii)] the graph on $\cV$ with an edge between $v$ and $v'$ whenever $\langle v,v'\rangle\neq0$ is connected;
\item[(iii)] the linear span of $\cV$ is dense in $\cH$.
\end{enumerate}
Then $G=U(\cH)$.
\end{lem}

\begin{proof}
Let $v,v'\in\cV$ with $s=\langle v,v'\rangle\neq0$. Then
\[
[iP_v,iP_{v'}]=-\Lambda_{v,v'}(s),\qquad [iP_v,\Lambda_{v,v'}(s)]=\Lambda_{v,v'}(is)-2|s|^2\,iP_v .
\]
By Lemma~\ref{lem:lie}, $\Lambda_{v,v'}(s)$ and $\Lambda_{v,v'}(is)$ are generators, and hence so is $\Lambda_{v,v'}(\lambda)$ for every
$\lambda\in\CC$. For $y\in\cV$ all $\Lambda_{y,y}(\lambda)$ are real multiples of the generator $iP_y$. So \eqref{eq:bracket} shows: if
$y\in\cV$ and all $\Lambda_{x,y}(\lambda)$ and $\Lambda_{y,z}(\lambda)$ are generators, then so are all $\Lambda_{x,z}(\lambda)$. By (ii)
and induction along paths, $\Lambda_{v,v'}(\lambda)$ is a generator for all $v,v'\in\cV$ and $\lambda\in\CC$.

For fixed $y\in\cH$ the set of all $x\in\cH$ such that $\Lambda_{x,y}(\lambda)$ is a generator for every $\lambda$ is a complex linear
subspace, and it is closed because $\mathfrak l(G)$ is norm closed. For $y\in\cV$ it contains $\cV$, so by (iii) it is $\cH$. Since
$\Lambda_{x,y}(\lambda)=\Lambda_{y,x}(-\bar\lambda)$, for every $x\in\cH$ the corresponding set of all $y$ also contains $\cV$ and
is $\cH$. In particular $iP_x=\frac12\Lambda_{x,x}(i)$ is a generator for every unit vector $x\in\cH$. Lemma~\ref{lem:steps} with
$\cK=\cH$ gives $G=U(\cH)$.
\end{proof}

\begin{rem*}
Let the group $\Gamma=\langle S\rangle\le U(\cH)$ be irreducible, let $G$ be its strong closure in $U(\cH)$, and let $\psi$ be a unit vector
with $\langle\psi,s\psi\rangle\neq0$ for every $s\in S$. If $e^{itP_\psi}\in G$ for all $t$, then Lemma~\ref{lem:span} applies to the orbit $\cV=\Gamma\psi$: conjugation gives
(i), the vertices $W\psi$ and $Ws^{\pm1}\psi$ are joined for every $W\in\Gamma$ and $s\in S$, and the closed span of $\Gamma\psi$ is $\cH$ by irreducibility. A single
phase $I+(e^{i\vartheta}-1)P_\psi\in G$ with $\vartheta/(2\pi)\notin\QQ$ suffices, because its powers are norm dense in
$\{e^{itP_\psi}:t\in\RR\}$.
\end{rem*}

\subsection{Phase estimates}
In the strong-universality construction through Section~\ref{sec:global}, closures of unitary groups are taken relative to the
unitary group. Every strong limit of unitaries that is used there to produce a new element of such a closure has a unitary
limit.

\begin{lem}\label{lem:phase}
There is a real-analytic function $\phi:\RR\to\RR$ with $\Phi_b(x)=e^{i\phi(x)}$ and $\phi(x)\to0$ as $x\to-\infty$. For every real $x$,
\[
\phi(x)>0,\qquad \phi'(x)>0,\qquad \phi''(x)>0,\qquad \phi'''(x)>0,
\]
and $\phi(0)=\pi(b^2+b^{-2})/24$. For every $0<\rho<2\pi\min\{b,b^{-1}\}$ and every fixed nonnegative integer $j$,
$\phi^{(j)}(x)=O(e^{\rho x})$ as $x\to-\infty$. Consequently
\[
\Phi_b(x)=1+O(e^{\rho x})\quad(x\to-\infty),\qquad \Phi_b(x)=d_b^2e^{i\pi x^2}(1+O(e^{-\rho x}))\quad(x\to+\infty).
\]
\end{lem}

\begin{proof}
Use the logarithm given by the defining contour integral. Move its contour to $\Ima w=v$, where $0<v<\pi\min\{b,b^{-1}\}$. No pole
is crossed, since both contours pass above zero and below the first pole $i\pi\min\{b,b^{-1}\}$ on the positive imaginary axis. On the shifted line the exponential has modulus $e^{2vx}$, while the remaining
factor and each of its polynomial multiples are integrable. Differentiating any fixed number of times therefore proves the asserted
bounds with $\rho=2v$, and specifies the branch that tends to zero at $-\infty$. For complex $x$ with $|\Ima x|<\Ima c_b$ the integral
over the shifted line converges locally uniformly and is holomorphic in $x$. By \eqref{eq:unit}, $|\Phi_b|=1$ on $\RR$, so this logarithm is
purely imaginary there, and $\phi$ is defined as $-i$ times it. Hence $\phi$ is real-valued and real-analytic on $\RR$. At $x=0$ the integrand is odd in $w$, so the principal-value part of the integral vanishes, and the small
half-circle above the origin contributes $-\pi i$ times the residue of $(4w\sinh(bw)\sinh(w/b))^{-1}$ at $w=0$ (the $w^{-3}$ term
of the Laurent expansion contributes nothing). This residue is $-(b^2+b^{-2})/24$, which gives the value of $\phi(0)$.

Three derivatives remove the singularity at the origin, giving
\[
\phi'''(x)=4\int_0^\infty\frac{w^2\cos(2xw)}{\sinh(bw)\sinh(w/b)}\,dw.
\]
To see that this is strictly positive, put $h_a(w)=w/\sinh(aw)$ and use the Fourier transform
$\widehat h(t)=\int_\RR e^{-itw}h(w)\,dw$. The elementary identity
\[
\widehat h_a(t)=\frac{\pi^2}{2a^2}\sech^2\Bigl(\frac{\pi t}{2a}\Bigr)>0
\]
follows by integrating $e^{-i\xi z}/\cosh^2z$ on a rectangle of height $\pi$, evaluating the double pole at $i\pi/2$, and applying
Fourier inversion and scaling. The product-convolution formula now gives
\[
\phi'''(x)=\frac1\pi(\widehat h_b*\widehat h_{b^{-1}})(2x)>0.
\]
Integrating from $-\infty$, using the previously established limits of $\phi,\phi',\phi''$, proves their strict positivity.
Exponentiation gives the negative asymptotic; the inversion identity \eqref{eq:inv} gives the positive one.
\end{proof}

\section{Controlled translations and a localized one-mode phase}\label{sec:ctrl}

Let $G$ be the strong closure of the gate group $\Gamma_{b,m}$ relative to the unitary group. The strong topology on unitaries is
metrizable because the Hilbert space is separable. Throughout this section work with two modes; all operators constructed
below act as the identity on any remaining modes. Write
\[
D_j=\Phi(q_j),\qquad H_j=D_jp_jD_j^{-1},\qquad E_j=e^{i\pi q_j^2}.
\]
By Lemma~\ref{lem:refl} and Proposition~\ref{prop:quad}, the dressed reflections $S_1=D_1R_1D_1^{-1}$ and $S_2=PS_1P$ and the
quadratic phases $e^{6\pi iH_j^2}$ are words. The change of coordinates by $D_j$ is used only to verify identities;
it is not an additional gate.

\begin{prop}[Controlled translations]\label{prop:ctrl}
The operators
\begin{equation}\label{eq:XY}
X=e^{12\pi iH_1p_2},\qquad Y=e^{12\pi iH_1H_2}
\end{equation}
are words. Consequently, for every integer $n$,
\begin{equation}\label{eq:Vn}
V_n=X^nY^{-n}=\frac{\Phi(q_2+6nH_1)}{\Phi(q_2)}
\end{equation}
is a word.
\end{prop}

\begin{proof}
Conjugate by $D_1^{-1}$ and Fourier transform the first variable, writing $k$ for the resulting momentum coordinate. The reflection
$R_1$ becomes $Z_kJ$, where $Z_k=e^{2\pi ikq_2}$ and $(J\psi)(k,y)=\psi(-k,y)$. Since $J$ commutes with $A_2$, the group commutator
$K=[S_1,A_2]_{\rm grp}$ becomes
\[
[R_1,A_2]_{\rm grp}=Z_kA_2Z_{-k}A_2^{-1}=e^{\pi ik^2}e^{2\pi ik(2q_2-p_2)}.
\]
The operator $K$ is a word. Its conjugate $L=A_2KA_2^{-1}$ becomes
$e^{\pi ik^2}e^{2\pi ik(-q_2+2p_2)}$. By the Weyl relation, including the central factor, $KL^2$ becomes
\begin{equation}\label{eq:KL2}
e^{-3\pi ik^2}e^{6\pi ikp_2}.
\end{equation}
Indeed, the determinant of the two coefficient vectors $(2,-1)$ and $(-2,4)$ is six; the Weyl factor is therefore $e^{-6\pi ik^2}$,
in addition to the factor $e^{3\pi ik^2}$. Squaring \eqref{eq:KL2}, returning to the original coordinates, and multiplying by the
word $e^{6\pi iH_1^2}$ gives $X$.

In the jointly dressed coordinates, $S_1H_2S_1^{-1}=H_2-H_1$. The commuting quadratic phases of Proposition~\ref{prop:quad} therefore give
\[
e^{6\pi iH_1^2}e^{6\pi iH_2^2}e^{-6\pi i(H_2-H_1)^2}=e^{12\pi iH_1H_2}=Y
\]
as a word. Finally $Y=D_2XD_2^{-1}$, while $X^n$ translates $q_2$ to $q_2+6nH_1$. This proves \eqref{eq:Vn}. All functions in
that formula are defined by the joint functional calculus of the strongly commuting pair $(H_1,q_2)$.
\end{proof}

\begin{prop}[Third differences and a sign-controlled chirp]\label{prop:third}
Let $P_\pm=\one_{\RR_\pm}(H_1)$. The closure $G$ contains
\begin{equation}\label{eq:Cpm}
C_+=P_+\Phi(-q_2)+P_-\Phi(q_2)^{-1},\qquad C_-=P_-\Phi(-q_2)+P_+\Phi(q_2)^{-1},
\end{equation}
and the operator
\begin{equation}\label{eq:RH}
R_H=C_+C_-^{-1}=P_+d_b^2E_2+P_-d_b^{-2}E_2^{-1}.
\end{equation}
\end{prop}

\begin{proof}
By Proposition~\ref{prop:ctrl},
\begin{equation}\label{eq:Fn}
F_n=(X^{2n}V_nX^{-2n})(X^nV_n^{-2}X^{-n})V_n
\end{equation}
is a word. In the joint spectral representation it is the multiplier
\[
F_n=\frac{\Phi(q_2+18nH_1)\Phi(q_2+6nH_1)^3}{\Phi(q_2+12nH_1)^3\Phi(q_2)}.
\]
For real $s$ and $x$, set
\[
F_s(x)=\frac{\Phi(x+3s)\Phi(x+s)^3}{\Phi(x+2s)^3\Phi(x)}.
\]
The real-axis asymptotics
\[
\Phi(x)\longrightarrow1\quad(x\to-\infty),\qquad \Phi(x)\sim d_b^2e^{i\pi x^2}\quad(x\to+\infty)
\]
give
\begin{equation}\label{eq:Flim}
\lim_{s\to+\infty}F_s(x)=\Phi(-x),\qquad \lim_{s\to-\infty}F_s(x)=\Phi(x)^{-1}.
\end{equation}
Indeed, the quadratic identity $(x+3s)^2-3(x+2s)^2+3(x+s)^2=x^2$ leaves, in the positive limit, $d_b^2e^{i\pi x^2}/\Phi(x)=\Phi(-x)$.
Since $|F_s(x)|=1$ and $H_1$ has no zero eigenvalue, dominated convergence gives the strong unitary limits $C_\pm$ of $F_{\pm n}$ as
$n\to+\infty$. These limits belong to $G$. They commute, and the inversion identity \eqref{eq:inv} gives \eqref{eq:RH}.
\end{proof}

\begin{prop}[Unconditional Gaussian operations]\label{prop:gauss}
The closure $G$ contains $E_j^4=e^{4\pi iq_j^2}$ and $e^{4\pi ip_j^2}$ on either mode, the scalar $c^4I$, and the
two-mode Gaussian operator
\begin{equation}\label{eq:M}
M=e^{8\pi iq_1q_2}.
\end{equation}
\end{prop}

\begin{proof}
Suppress the second-mode subscript temporarily, writing $E=E_2$, $A=A_2$, and $\Pi=\cF_2^2$. Put
\[
X_0=E^{-1}A=c\cF_2^{-1},\qquad Z_0=X_0^2=c^2\Pi.
\]
The operator $Z_0$ commutes with $A$, $E$, and every other one-mode operator occurring in this calculation. The two branches
of the operator
\[
B_0=(R_H^{-1}A)^2(R_HA)^2\in G
\]
are both $Z_0(EA)^2$: on the positive branch the two squares are $d_b^{-4}Z_0$ and $d_b^4(EA)^2$, while on the negative branch they
are exchanged. Thus $B_0$ is an unconditional one-mode operator in $G$.

There is a useful exact identity, including its scalar:
\begin{equation}\label{eq:J0}
J_0=B_0AB_0A^{-1}=c^2\Pi E^2.
\end{equation}
To verify it algebraically, use $E=AX_0^{-1}$, $X_0^2=Z_0$, and $A^3=I$. They give
\[
B_0=Z_0^{-1}AX_0A^2X_0A,\qquad B_0AB_0A^{-1}=Z_0^{-1}(AX_0)^2=Z_0E^2.
\]
In particular $J_0^2=c^4E^4\in G$. Permutation gives the same operator on either mode. Since $A_j^2q_jA_j^{-2}=-p_j$, conjugation
by $A_j^2$ gives $c^4e^{4\pi ip_j^2}\in G$.

Because $D_1$ commutes with position multipliers, the exact reflection formula gives
\[
[S_1,c^4E_1^4]_{\rm grp}=[S_1,E_1^4]_{\rm grp}=e^{4\pi i((q_1+q_2)^2-q_1^2)}=ME_2^4.
\]
Both $S_1$ and $c^4E_1^4$ belong to $G$. So $ME_2^4\in G$, and therefore $N=c^{-4}M=(ME_2^4)(c^4E_2^4)^{-1}\in G$.

It remains to remove the scalars. By \eqref{eq:A3}, the operators $N$, $A_1NA_1^{-1}$ and $A_1^2NA_1^{-2}$ of $G$ are $c^{-4}$
times $e^{2\pi ikq_1}$, $e^{2\pi ik(p_1-q_1)}$ and $e^{-2\pi ikp_1}$, respectively, where $k=4q_2$ commutes with all operators
of the first mode. The three linear forms $q_1$, $p_1-q_1$, $-p_1$ sum to zero and their symplectic sum is $1$. So the Weyl
relation, in the form used in the proof of Proposition~\ref{prop:quad}, gives
$e^{2\pi ikq_1}e^{2\pi ik(p_1-q_1)}e^{-2\pi ikp_1}=e^{-i\pi k^2}=E_2^{-16}$. Hence
\[
N\,(A_1NA_1^{-1})\,(A_1^2NA_1^{-2})\,(c^4E_2^4)^4=c^{-12}E_2^{-16}\,c^{16}E_2^{16}=c^4I\in G.
\]
Consequently $E_j^4$, $e^{4\pi ip_j^2}$ and $M=c^4N$ belong to $G$. In particular, for every integer $n$, conjugation by
$e^{4\pi inp_j^2}\in G$ sends a local multiplier $f(q_j)$ to $f(q_j+4np_j)$. For $n=0$ this is the identity conjugation.
\end{proof}

\begin{prop}[A localized phase for every real $b>0$]\label{prop:w}
The closure $G$ contains the local multiplier $w(q_j)$ on either mode, where $w(0)=1$ and
\begin{equation}\label{eq:w}
w(x)=\begin{cases}\Phi_b(x)^{-1},&x<0,\\ \Phi_b(-x),&x>0.\end{cases}
\end{equation}
With $\phi$ as in Lemma~\ref{lem:phase}, $w=e^{i\alpha}$ with $\alpha(x)=\sgn(x)\,\phi(-|x|)$. Thus $w$ is unimodular,
$w(-x)=\overline{w(x)}$, and $w-1=O(e^{-\rho|x|})$ for every $0<\rho<2\pi\min\{b,b^{-1}\}$; in particular
$w-1\in L^1(\RR)\cap L^2(\RR)$. The phase $\alpha$ is real analytic and strictly decreasing on each open half-line, with
$\alpha((-\infty,0))=(-\phi(0),0)$ and $\alpha((0,\infty))=(0,\phi(0))$.
\end{prop}

\begin{proof}
By Proposition~\ref{prop:gauss}, $M\in G$. Since $M$ commutes with $D_1$, direct conjugation gives
\[
M^nH_1M^{-n}=H_1-4nq_2,\qquad M^nq_2M^{-n}=q_2.
\]
Consequently $M^nC_-M^{-n}$ is given by \eqref{eq:Cpm}, with the sign of $H_1$ replaced by the sign of $H_1-4nq_2$. The operators
$H_1$ and $q_2$ strongly commute, and their joint spectral measure is absolutely continuous, since $D_1$ makes it unitarily
equivalent to that of $(p_1,q_2)$. For almost every pair $(k,x)$ in their joint spectral representation,
\[
\sgn(k-4nx)\longrightarrow-\sgn(x)\qquad(n\to+\infty).
\]
Dominated convergence therefore proves the strong limit
\[
M^nC_-M^{-n}\longrightarrow\one_{(0,\infty)}(q_2)\,\Phi(-q_2)+\one_{(-\infty,0)}(q_2)\,\Phi(q_2)^{-1}=w(q_2).
\]
Every operator on the left belongs to $G$. The limit is unitary, so
$w(q_2)\in G$; permutation gives $w(q_1)$.

On $\RR$, $\Phi=e^{i\phi}$, so $w(x)=e^{-i\phi(x)}$ for $x<0$ and $w(x)=e^{i\phi(-x)}$ for $x>0$. Lemma~\ref{lem:phase} gives the
decay, the real analyticity and monotonicity of $\alpha$ on each half-line, and its ranges.
\end{proof}

\section{Finite-rank rotations and local unitary control}\label{sec:local}

\subsection{Finite-rank rotations from double commutators}
The next lemma is a norm estimate for one-mode unitaries. It is applied in Corollary~\ref{cor:flows} to a strongly closed group,
which therefore contains the norm limits as well.

\begin{lem}[Norm extraction of real rank-two controls]\label{lem:rank2}
Let $\omega_1,\omega_2,\omega_3$ be unimodular functions, and put $f=\omega_1-1$, $h=\omega_2-1$, and $g=\omega_3-1$. Assume that
$f,h,g\in L^1\cap L^2$, that $x^2f,x^2h,xg\in L^2$, that $\|g\|_2>0$, and that $\langle f,h\rangle\in\RR$. Suppose a
unitary group contains $\omega_1(q)$, $\omega_2(q)$, and $\omega_3(q+ap)$ for an unbounded sequence of positive $a$. Then its norm
closure contains
\[
\exp\bigl(t(|h\rangle\langle f|-|f\rangle\langle h|)\bigr)\qquad(t\in\RR).
\]
\end{lem}

\begin{proof}
Passing to a subsequence, we may assume that $a\to\infty$; all $O(\cdot)$ below refer to this limit.
Set $s=\|g\|_2$, $F=f(q)$, $G_a=g(q+ap)$, $W_a=I+G_a$ and $E_a=e^{i\pi q^2/a}$. Since
$E_a^{-1}(ap)E_a=q+ap$ and $p=\cF^{-1}q\cF$,
\begin{equation}\label{eq:Gafourier}
G_a=E_a^{-1}\cF^{-1}g(aq)\,\cF E_a ,
\end{equation}
where $g(aq)$ is multiplication by $\xi\mapsto g(a\xi)$. Define
\[
v_a=E_a^{-1}\cF^{-1}[g(a\,\cdot)]\in L^2(\RR),\qquad \|v_a\|=\|g(a\,\cdot)\|_2=s\,a^{-1/2}.
\]

\emph{Three simple bounds.} Since $\|\cF^{-1}u\|_\infty\le\|u\|_1$, one has
$\|v_a\|_\infty\le\|g(a\,\cdot)\|_1=a^{-1}\|g\|_1$. Hence
\begin{equation}\label{eq:vabounds}
|\langle f,v_a\rangle|\le a^{-1}\|g\|_1\|f\|_1,\qquad \|Fv_a\|\le a^{-1}\|g\|_1\|f\|_2 .
\end{equation}
Similarly $\|\cF E_af\|_\infty\le\|f\|_1$, so \eqref{eq:Gafourier} gives
\begin{equation}\label{eq:Gaf}
\|G_af\|\le\|g(a\,\cdot)\|_2\|f\|_1=s\,a^{-1/2}\|f\|_1 .
\end{equation}

\emph{The rank-one approximation.} Let $\psi\in L^2(\RR)$. Then $\bar f\psi\in L^1\cap L^2$. By \eqref{eq:Gafourier} and
the definition of $v_a$, the vector $(G_aF^*-|v_a\rangle\langle f|)\psi$ is the image under the unitary $E_a^{-1}\cF^{-1}$ of the
function
\[
\xi\longmapsto g(a\xi)\int_\RR\bigl(e^{-2\pi ix\xi+i\pi x^2/a}-1\bigr)\overline{f(x)}\,\psi(x)\,dx .
\]
By $|e^{it}-1|\le|t|$ and the Cauchy--Schwarz inequality, the integral is at most
$\bigl(2\pi|\xi|\,\|xf\|_2+\pi a^{-1}\|x^2f\|_2\bigr)\|\psi\|_2$. Since $\|\xi g(a\xi)\|_2=a^{-3/2}\|xg\|_2$ and
$\|g(a\,\cdot)\|_2=a^{-1/2}\|g\|_2$, this proves
\begin{equation}\label{eq:rankone}
\bigl\|G_aF^*-|v_a\rangle\langle f|\bigr\|\le a^{-3/2}\bigl(2\pi\|xg\|_2\|xf\|_2+\pi\|g\|_2\|x^2f\|_2\bigr).
\end{equation}
Here $xf\in L^2$ because $|x|\le1+x^2$. All these bounds hold for $h$ in place of $f$.

\emph{The first commutator.} Let $U=I+F=\omega_1(q)$ and $C_a(f)=[U,W_a]_{\rm grp}=UW_aU^*W_a^*$. Unitarity gives the exact identity
\[
C_a(f)-I=G_aF^*-FG_a^*+G_aF^*G_a^*+FG_aF^*W_a^* .
\]
The last two terms are $O(a^{-1})$ in norm. Indeed $\|F\|,\|G_a\|\le2$ and $\|W_a\|=1$, and by \eqref{eq:rankone}, \eqref{eq:Gaf} and
\eqref{eq:vabounds},
\begin{align*}
G_aF^*G_a^*&=|v_a\rangle\langle G_af|+O(a^{-3/2}), & \|v_a\|\,\|G_af\|&\le a^{-1}s^2\|f\|_1,\\
FG_aF^*&=|Fv_a\rangle\langle f|+O(a^{-3/2}), & \|Fv_a\|\,\|f\|&\le a^{-1}\|g\|_1\|f\|_2^2 .
\end{align*}
Consequently, with $Z_a(f)=|v_a\rangle\langle f|-|f\rangle\langle v_a|=O(a^{-1/2})$,
\[
C_a(f)=I+Z_a(f)+O(a^{-1})
\]
in operator norm, and likewise for $h$.

\emph{The double commutator.} For unitaries $C$, $D$ one has
$[C,D]_{\rm grp}-I=[C-I,D-I]\,C^*D^*$. With $C=C_a(f)$ and $D=C_a(h)$ the
additive commutator is $[Z_a(f),Z_a(h)]+O(a^{-3/2})=O(a^{-1})$, and $C^*D^*=I+O(a^{-1/2})$. Hence
\[
T_a:=[C_a(f),C_a(h)]_{\rm grp}=I+[Z_a(f),Z_a(h)]+O(a^{-3/2}).
\]
Put $Y=|h\rangle\langle f|-|f\rangle\langle h|$. Multiplying out,
\begin{align*}
[Z_a(f),Z_a(h)]={}&\|v_a\|^2\,Y+\bigl(\langle h,f\rangle-\langle f,h\rangle\bigr)|v_a\rangle\langle v_a|\\
&+\langle f,v_a\rangle|v_a\rangle\langle h|-\langle v_a,f\rangle|h\rangle\langle v_a|
+\langle v_a,h\rangle|f\rangle\langle v_a|-\langle h,v_a\rangle|v_a\rangle\langle f| .
\end{align*}
The second term vanishes because $\langle f,h\rangle$ is real, and the last four are $O(a^{-3/2})$ by \eqref{eq:vabounds}. Since
$\|v_a\|^2=s^2/a$,
\[
T_a=I+\frac{s^2}{a}Y+O(a^{-3/2})
\]
in operator norm.

\emph{Powers.} Let $t\ge0$, $\delta_a=s^2/a$ and $n_a=\lfloor t/\delta_a\rfloor$. The operator $Y$ is bounded and skew-adjoint, so
$e^{\delta_aY}$ is unitary, and $\|T_a-e^{\delta_aY}\|=O(a^{-3/2})$. Telescoping gives
\[
\|T_a^{n_a}-e^{n_a\delta_aY}\|\le n_a\|T_a-e^{\delta_aY}\|=O(a^{-1/2}),
\]
uniformly for $t$ in bounded intervals, and $n_a\delta_a\to t$. So $T_a^{n_a}\to e^{tY}$ in norm as $a\to\infty$ along this subsequence.
Negative times follow by inversion.
\end{proof}

\begin{cor}\label{cor:flows}
Let $G\le U(L^2(\RR))$ be strongly closed relative to the unitary group, and suppose that $G$ contains $w(q)$ and a scalar multiple
of $e^{4\pi ip^2}$. Then $G$ contains
\begin{equation}\label{eq:flows}
\exp\bigl(t(|f_k\rangle\langle f_j|-|f_j\rangle\langle f_k|)\bigr),\qquad f_j=w^j-1,\qquad j,k\in\ZZ,\ t\in\RR.
\end{equation}
\end{cor}

\begin{proof}
Conjugating $w(q)$ by the $n$th power of the scalar multiple of $e^{4\pi ip^2}$ gives $w(q+4np)$; its scalar factor cancels. Thus
Lemma~\ref{lem:rank2} applies with $a=4n$, $\omega_3=w$, and $\omega_1=w^j$, $\omega_2=w^k$. Exponential decay gives all weighted
integrability assumptions. Moreover $\|w-1\|_2>0$, since $w=e^{-i\phi}$ on $(-\infty,0)$ and $0<\phi(x)<2\pi$ for $x$ sufficiently negative. The antiunitary conjugation $J\psi(x)=\overline{\psi(-x)}$ fixes every $f_j$, because
$w(-x)=\overline{w(x)}$, so every $\langle f_j,f_k\rangle$ is real. Norm limits are strong limits, and $G$ is strongly closed.
\end{proof}

\subsection{The localized phase generates all one-mode unitaries}
Throughout this subsection $w$ is the localized phase of Proposition~\ref{prop:w}, $g=e^{4\pi iq^2}$, $J\psi(x)=\overline{\psi(-x)}$,
and $f_j=w^j-1$ for $j\in\ZZ$. Let $\cK$ be the closed complex span of the functions $f_j$, and let $\cK_\RR$ be their closed real
span.

\begin{lem}[The real control space]\label{lem:K}
The space $\cK$ is precisely the closed subspace of $L^2(\RR)$ consisting of measurable functions of $w$. It is
infinite-dimensional, $J$ restricts to a conjugation on it, and $\cK_\RR=\{v\in\cK:Jv=v\}$. In any strongly closed group containing
the flows \eqref{eq:flows}, these flows give the special orthogonal group of every finite-dimensional subspace $E\subset\cK_\RR$,
extended complex linearly to the complex span of $E$ and by the identity on the orthogonal complement of this span.
\end{lem}

\begin{proof}
Let $\mu$ be the pushforward of Lebesgue measure by $w$. The measure $d\nu(z)=|z-1|^2d\mu(z)$ is finite because $w-1\in L^2$. The
set $w^{-1}(1)$ is finite, because $\alpha$ is bounded and is strictly monotone on each open half-line. Hence $\mu(\{1\})=0$, and $\mu$ is
$\sigma$-finite: for every $\delta>0$,
\[
\mu\{z:|z-1|\ge\delta\}\le\delta^{-2}\nu(\TT)<\infty.
\]
Multiplication by $z-1$ is therefore a unitary map from $L^2(\nu)$ onto $L^2(\mu)$. Trigonometric polynomials are dense in $L^2$ of
a finite Borel measure on the circle. Since
\[
(w-1)w^j=(w^{j+1}-1)-(w^j-1),
\]
the functions $f_j$ span a dense subspace of $L^2(\mu)$, proving the first assertion. The image of either half-line contains an arc,
so this space is infinite-dimensional. As each spanning vector is fixed by $J$, averaging a complex linear approximation with its
$J$-image proves the assertion about the real subspace. Bilinearity and norm-continuity of the rank-two skew operators extend
\eqref{eq:flows} to every pair of vectors in $\cK_\RR$, by Lemma~\ref{lem:lie}. The elementary plane rotations generate the
finite-dimensional special orthogonal groups.
\end{proof}

In what follows, a \emph{real} vector in $\cK$ means a vector fixed by $J$. The inner product of two such vectors is real, so
$\cK_\RR$ is a real Hilbert space with the restricted inner product. 

\begin{lem}[A Gaussian phase breaks the real structure]\label{lem:break}
There are orthonormal vectors $v_1,v_2\in\cK_\RR$, with $v_1v_2=0$ almost everywhere, such that, writing $\gamma_1=\langle v_1,gv_1\rangle$
and $\gamma_2=\langle v_2,gv_2\rangle$, one has $\gamma_1\neq0$ and $\Ima(\gamma_1\bar\gamma_2)\neq0$.
\end{lem}

\begin{proof}
By Proposition~\ref{prop:w}, $w=e^{i\alpha}$ with $\alpha(x)=\sgn(x)\,\phi(-|x|)$, where $\phi$ is continuous, positive,
strictly increasing and tends to $0$ at $-\infty$ (Lemma~\ref{lem:phase}). Fix $R>0$ with $\phi(-R)<\pi$. On $[R,\infty)$ the phase
$\alpha(x)=\phi(-x)$ is strictly decreasing with values in $(0,\pi)$. So $w$ is injective on $[R,\infty)$ and takes its
values there in the open upper half of the unit circle. Since $w(-x)=\overline{w(x)}$, it is also injective on
$(-\infty,-R]$, with values in the open lower half. In particular
\begin{equation}\label{eq:tails}
w([R,\infty))\cap w((-\infty,-R])=\varnothing .
\end{equation}

Let $z\in\{1,i\}$ and $L>R$, and put
\[
K_z=\bigl\{x\in[R,L]:|e^{4\pi ix^2}-z|\le\tfrac18\bigr\},\qquad B_z=w(K_z)\cup\{\bar u:u\in w(K_z)\} .
\]
The sets $K_1$ and $K_i$ are compact and disjoint, and $w$ is continuous on $[R,\infty)$. Hence $B_1$ and $B_i$ are compact,
invariant under complex conjugation,
and disjoint, by the injectivity of $w$ on $[R,\infty)$ and by \eqref{eq:tails}. For the same two reasons, a point $x$ with
$|x|\ge R$ and $w(x)\in B_z$ belongs to $K_z\cup(-K_z)$. Therefore
\begin{equation}\label{eq:preimage}
w^{-1}(B_z)=K_z\cup(-K_z)\cup N_z,\qquad N_z\subseteq(-R,R).
\end{equation}
Write $|\cdot|$ for Lebesgue measure. We claim that $|K_z|\to\infty$ as $L\to\infty$. Indeed, the set
$\{u\ge0:|e^{4\pi iu}-z|\le\frac18\}$ is periodic with period $\frac12$ and meets every period interval in a set of
measure $m>0$. Under the substitution $u=x^2$, an interval $[\frac n2,\frac{n+1}2]\subseteq[R^2,L^2]$ therefore contributes
at least $m/(2\sqrt{(n+1)/2})$ to $|K_z|$, and the sum of these lower bounds over $n$ diverges as $L\to\infty$.

Choose $L$ so large that $|K_z|\ge16R$ for $z=1$ and for $z=i$, and define
\[
v_1=|w^{-1}(B_1)|^{-1/2}\,\one_{B_1}\circ w,\qquad v_2=|w^{-1}(B_i)|^{-1/2}\,\one_{B_i}\circ w .
\]
By \eqref{eq:preimage}, $0<|w^{-1}(B_z)|\le2L$, so these are unit vectors. They are square-integrable functions of $w$, hence
they belong to $\cK$ by Lemma~\ref{lem:K}. One has $v_1v_2=0$ because $B_1\cap B_i=\varnothing$; in particular they
are orthogonal. They are real-valued, and they are even because $B_z$ is invariant under complex conjugation and
$w(-x)=\overline{w(x)}$. Thus
$Jv_j=v_j$, that is, $v_j\in\cK_\RR$.

Finally, $\gamma_1-1$ and $\gamma_2-i$ are the mean values of $e^{4\pi ix^2}-z$ over $w^{-1}(B_z)$ for $z=1$ and $z=i$,
respectively. Since $e^{4\pi ix^2}$ is even, \eqref{eq:preimage} gives
\[
\frac{1}{|w^{-1}(B_z)|}\int_{w^{-1}(B_z)}\bigl(e^{4\pi ix^2}-z\bigr)\,dx
=\frac{1}{2|K_z|+|N_z|}\Bigl(2\int_{K_z}\bigl(e^{4\pi ix^2}-z\bigr)\,dx+\int_{N_z}\bigl(e^{4\pi ix^2}-z\bigr)\,dx\Bigr).
\]
On $K_z$ the integrand is bounded by $\frac18$, and on $N_z$ by $2$, while $|N_z|\le2R$. Hence
\[
|\gamma_1-1|\le\frac18+\frac{2R}{|K_1|}\le\frac14,\qquad|\gamma_2-i|\le\frac18+\frac{2R}{|K_i|}\le\frac14 .
\]
In particular $\gamma_1\neq0$. Moreover $|\gamma_2|\le1$, so
\[
|\gamma_1\bar\gamma_2+i|\le|\gamma_1-1|\,|\gamma_2|+|\bar\gamma_2+i|=|\gamma_1-1|\,|\gamma_2|+|\gamma_2-i|\le\tfrac12 ,
\]
and therefore $\Ima(\gamma_1\bar\gamma_2)\le-\frac12$.
\end{proof}

\begin{prop}[Unitary control on the control space]\label{prop:UK}
Let $G\le U(L^2(\RR))$ be strongly closed relative to the unitary group and contain the flows \eqref{eq:flows} and a scalar
multiple of $g$. Then $G$ contains every unitary of $\cK$, extended by the identity on $\cK^\perp$. In particular $e^{itP_v}\in G$
for every unit vector $v\in\cK$ and every $t\in\RR$.
\end{prop}

\begin{proof}
We use the operators $\Lambda_{x,y}(\lambda)$ and formula \eqref{eq:bracket}; generators are the elements of $\mathfrak l(G)$. Inner products
of vectors in $\cK_\RR$ are real. For $x,y\in\cK_\RR$ the operator $\Lambda_{x,y}(1)$ is a real multiple of the infinitesimal rotation of a
plane in $\cK_\RR$ (or zero), so it is a generator by Lemma~\ref{lem:K}. Since $\cK_\RR$ is infinite-dimensional, for any finitely
many vectors there is an orthonormal sequence $(h_n)$ in $\cK_\RR$ orthogonal to them; recall that $P_{h_n}\to0$ strongly.

\emph{Reflections.} For a unit vector $u\in\cK_\RR$ put $r_u=I-2P_u$. Choose $(h_n)$ orthogonal to $u$. Then
$r_ur_{h_n}=e^{\pi\Lambda_{u,h_n}(1)}\in G$ converges strongly to $r_u$. So $r_u\in G$.

\emph{One imaginary generator.} Let $v_1,v_2,\gamma_1,\gamma_2$ be as in Lemma~\ref{lem:break}, and put
$Y=g\Lambda_{v_1,v_2}(1)g^{-1}=\Lambda_{gv_1,gv_2}(1)$. This is a generator by Lemma~\ref{lem:lie}. Write $r_1=r_{v_1}$ and $r_2=r_{v_2}$. Since
$v_1v_2=0$ almost everywhere, $r_1gv_2=gv_2$ and $r_2gv_1=gv_1$, while $gv_j-r_jgv_j=2\gamma_jv_j$. Hence
\[
Y-r_1Yr_1-r_2Yr_2+r_1r_2Yr_2r_1=\Lambda_{2\gamma_1v_1,\,2\gamma_2v_2}(1)=4\Lambda_{v_1,v_2}(\gamma_1\bar\gamma_2)
\]
is a generator. Subtract $4\,\mathrm{Re}(\gamma_1\bar\gamma_2)\Lambda_{v_1,v_2}(1)$. Since $\Ima(\gamma_1\bar\gamma_2)\neq0$,
$\Lambda_{v_1,v_2}(i)$ is a generator.

\emph{One rank-one phase.} For a unit vector $h\in\cK_\RR$ orthogonal to $v_1,v_2$, \eqref{eq:bracket} gives the generators
\[
[\Lambda_{v_1,v_2}(i),\Lambda_{v_2,h}(1)]=\Lambda_{v_1,h}(i),\qquad [\Lambda_{v_1,h}(i),\Lambda_{h,v_1}(1)]=2i(P_{v_1}-P_h).
\]
So $e^{itP_{v_1}}e^{-itP_h}\in G$ for all real $t$. Let $h$ run through an orthonormal sequence. The strong limit is $e^{itP_{v_1}}$,
and hence $iP_{v_1}$ is a generator.

\emph{All rank-one phases.} For $x,y\in\cK_\RR$, \eqref{eq:bracket} gives
\begin{align*}
[\Lambda_{v_1,v_1}(i),\Lambda_{v_1,x}(1)]&=2\Lambda_{v_1,x}(i)-2\langle v_1,x\rangle\Lambda_{v_1,v_1}(i),\\
[\Lambda_{x,v_1}(i),\Lambda_{v_1,y}(1)]&=\Lambda_{x,y}(i)-\langle v_1,y\rangle\Lambda_{x,v_1}(i)+\langle x,v_1\rangle\Lambda_{v_1,y}(i)
-\langle y,x\rangle\Lambda_{v_1,v_1}(i).
\end{align*}
By the first line and $\Lambda_{x,v_1}(i)=\Lambda_{v_1,x}(i)$, these are generators for every $x$; by the second line,
$\Lambda_{x,y}(i)$ is a generator for all $x,y\in\cK_\RR$. Every unit vector $v\in\cK$ has the form $v=x+iy$ with $x,y\in\cK_\RR$, and
\[
iP_v=\tfrac12\Lambda_{x,x}(i)+\tfrac12\Lambda_{y,y}(i)+\Lambda_{x,y}(1).
\]
So $e^{itP_v}\in G$ for every unit vector $v\in\cK$ and every $t\in\RR$. If $U$ is a unitary of $\cK$, extended by the identity on
$\cK^\perp$, then $(U-I)L^2(\RR)\subseteq\cK$, and Lemma~\ref{lem:steps} gives $U\in G$.
\end{proof}

\begin{lem}[Joint injectivity]\label{lem:inj}
There is a countable set $N\subset\RR$ such that the map $\Theta(x)=(e^{4\pi ix^2},w(x))\in\TT^2$ is injective on
$\RR\setminus N$. Consequently the von Neumann algebra generated by the multiplication operators $g$ and $w(q)$ is $L^\infty(\RR)$.
\end{lem}

\begin{proof}
Let $x,y\neq0$, $y\neq x$, with $\Theta(x)=\Theta(y)$. Then $y^2=x^2+C$ with $C\in\frac12\ZZ$, and $\alpha(y)=\alpha(x)+2\pi k$ with
$k\in\ZZ$. With $r=|x|$, $\sigma=\sgn x$ and $\tau=\sgn y$, the second condition says that $r$ is a zero of
\[
E_{C,k,\sigma,\tau}(r)=\tau\,\phi\bigl(-\sqrt{r^2+C}\bigr)-\sigma\,\phi(-r)-2\pi k,
\]
which is real-analytic on $I_C=(\sqrt{\max\{0,-C\}},\infty)$. Suppose $E_{C,k,\sigma,\tau}\equiv0$. Letting $r\to\infty$ gives
$k=0$. If $\tau=-\sigma$, the identity says $\phi(-\sqrt{r^2+C})+\phi(-r)=0$, which is impossible since $\phi>0$. If $\tau=\sigma$,
strict monotonicity of $\phi$ forces $C=0$ and hence $y=x$, which is excluded. Hence every $E_{C,k,\sigma,\tau}$ arising in this
way is not identically zero and has countably many zeros in $I_C$. Let $N$ consist of $0$ and the points $\sigma r$ with $r$ such a
zero. If $x,y\in\RR\setminus N$ and $\Theta(x)=\Theta(y)$, then $x,y\neq0$, and the argument above gives $y=x$. So $\Theta$ is
injective on the Borel set $\RR\setminus N$. By the Lusin--Souslin theorem \cite[Corollary~15.2]{Kechris},
its image is Borel and its
inverse on that image is Borel. Hence every bounded Borel function on $\RR$ coincides almost everywhere with $h\circ\Theta$ for a
bounded Borel function $h$ on $\TT^2$, and the joint bounded Borel functional calculus of $g$ and $w(q)$ gives the last assertion.
\end{proof}

\begin{thm}[Completion of local control]\label{thm:local}
Let $G\le U(L^2(\RR))$ be strongly closed relative to the unitary group and contain $w(q)$ and scalar multiples of
$g=e^{4\pi iq^2}$ and of $e^{4\pi ip^2}$. Then $G=U(L^2(\RR))$.
\end{thm}

\begin{proof}
By Corollary~\ref{cor:flows} and Proposition~\ref{prop:UK}, $e^{itP_v}\in G$ for every unit vector $v\in\cK$ and every $t\in\RR$.
We apply Lemma~\ref{lem:span} to
\[
\cV=\bigcup_{k\in\ZZ}g^kS(\cK),
\]
where $S(\cK)$ is the unit sphere of $\cK$.
(i) Conjugation by a scalar multiple of $g^k$ gives $e^{itP_{g^kv}}=g^ke^{itP_v}g^{-k}\in G$.
(ii) Each layer $g^kS(\cK)$ is connected, since $(v+v')/\sqrt2$ is a unit vector joining orthogonal unit vectors $v,v'$.
Consecutive layers are joined, because $\langle g^kv_1,g^{k+1}v_1\rangle=\langle v_1,gv_1\rangle=\gamma_1\neq0$ by
Lemma~\ref{lem:break}.
(iii) For bounded Borel $F$ on $\TT$, the function $F(w)(w-1)$ lies in $\cK$ by Lemma~\ref{lem:K}, so $g^kF(w)(w-1)$ lies in the span of $\cV$ for
every $k\in\ZZ$. Hence the span of $\cV$ contains $\cN_0(w-1)$, where $\cN_0$ is the unital $*$-algebra spanned by the multipliers $g^kF(w)$. By Lemma~\ref{lem:inj} and the
bicommutant theorem, $\cN_0$ is strongly dense in $L^\infty(\RR)$. Applied to the single vector $w-1$, this shows that the closed
span of $\cV$ contains $m(w-1)$ for every $m\in L^\infty(\RR)$. These are dense in $L^2(\RR)$, because $w-1\neq0$ almost
everywhere, as shown in the proof of Lemma~\ref{lem:K}.

Lemma~\ref{lem:span} gives $G=U(L^2(\RR))$.
\end{proof}

\begin{rem}[The case $b^2+b^{-2}\le24$]\label{rem:injective}
If $\phi(0)=\pi(b^2+b^{-2})/24\le\pi$, then on $\RR\setminus\{0\}$ the phase $\alpha$ takes values in
$(-\pi,0)\cup(0,\pi)$, and it is injective on each open
half-line, so $w$ is injective on $\RR\setminus\{0\}$. More precisely, $w$ maps the two open half-lines homeomorphically onto two disjoint
open arcs. So every Borel function on $\RR\setminus\{0\}$ is a Borel function of $w$. Hence $\cK=L^2(\RR)$ by Lemma~\ref{lem:K}, and the
argument shortens. In Lemma~\ref{lem:break} one can take for $v_1,v_2$ the normalized indicator functions of the
symmetric pairs $\pm[x_j-\delta,x_j+\delta]$ with $x_1=1/\sqrt2$ and $x_2=1/(2\sqrt2)$; as $\delta\to0$,
$\langle v_1,gv_1\rangle\to1$ and $\langle v_2,gv_2\rangle\to i$. Proposition~\ref{prop:UK} then gives $U(\cK)=U(L^2(\RR))$
directly, without Lemma~\ref{lem:inj} and without the spreading step of
Theorem~\ref{thm:local}. This covers $\sqrt{12-\sqrt{143}}\le b\le\sqrt{12+\sqrt{143}}$, which contains the
interval $0.2044\le b\le4.8947$, and in particular $b=1$.
\end{rem}

\begin{cor}[Full local control for every $b>0$]\label{cor:local}
For $m\ge2$, the strong closure of $\Gamma_{b,m}$ relative to the unitary group contains every unitary acting on one mode and
as the identity on the others.
\end{cor}

\begin{proof}
For a fixed mode $j$, let $G_j$ consist of the one-mode unitaries whose extension by the identity belongs to the strong closure
of $\Gamma_{b,m}$. It is a strongly closed subgroup, because $U\mapsto U\otimes I$ is strongly continuous on the unitary group. The
constructions of Section~\ref{sec:ctrl} use any second mode and end with operators
local on $j$. By Propositions~\ref{prop:gauss} and~\ref{prop:w}, $G_j$ contains $w(q)$, $e^{4\pi iq^2}$ and
$e^{4\pi ip^2}$. Theorem~\ref{thm:local} gives $G_j=U(L^2(\RR))$.
\end{proof}

\section{From local unitary control to full unitary control}\label{sec:global}

\begin{lem}[A product rank-one phase from a controlled position phase]\label{lem:packet}
Let $\cH'=L^2(\RR^r)$ and $\cH''=L^2(\RR)$, with $r\ge1$. Let $G\le U(\cH'\otimes\cH'')$ be strongly closed. Suppose that $G$
contains every local unitary on either factor and contains
\[
M=e^{i\kappa q_1q_{r+1}},\qquad\kappa\neq0.
\]
Then $G$ contains $e^{itP_{e\otimes f}}$ for all real $t$ and every unit product vector $e\otimes f$.
\end{lem}

\begin{proof}
Since $\|e\|\,\|f\|=1$, we may rescale $e$ and $f$ to unit vectors without changing $e\otimes f$. Fix orthonormal bases $(e_j)_{j\ge0}$ and
$(f_k)_{k\ge0}$ with $e_0=e$ and $f_0=f$. It is enough to treat $t\neq0$.
Choose $x_0,y_0\neq0$ with $\kappa x_0y_0=t$, and let $\delta_n\downarrow0$. For each $n$, choose normalized one-variable functions
$\xi_{n,0},\dots,\xi_{n,n}$ with mutually disjoint supports, such that $\xi_{n,0}$ is supported in $(x_0-\delta_n,x_0+\delta_n)$ and all
the other functions are supported in $(-\delta_n,\delta_n)$. Choose $\eta_{n,0},\dots,\eta_{n,n}$ in the same way with $y_0$ in place
of $x_0$.

Fix a unit vector $w_0\in L^2(\RR^{r-1})$ when $r>1$. There are local unitaries $A_n$ and $B_n$ such that
\[
A_ne_j=\xi_{n,j}\otimes w_0,\qquad B_nf_k=\eta_{n,k}\qquad(0\le j,k\le n);
\]
when $r=1$, omit the factor $w_0$. Indeed, these are correspondences between finite orthonormal lists, and each extends to a
unitary. Set
\[
W_n=(A_n^*\otimes B_n^*)M(A_n\otimes B_n)\in G.
\]
On the support of each encoded product vector,
\[
|xy-x_0y_0\,\delta_{j0}\delta_{k0}|\le\delta_n(|x_0|+|y_0|+\delta_n).
\]
Using $|e^{is}-e^{it}|\le|s-t|$, we obtain
\[
\bigl\|W_n(e_j\otimes f_k)-e^{it\delta_{j0}\delta_{k0}}e_j\otimes f_k\bigr\|\le|\kappa|\delta_n(|x_0|+|y_0|+\delta_n)\qquad(j,k\le n).
\]
For every fixed basis vector the right side tends to zero. Uniform boundedness of the unitaries therefore gives
\[
W_n\longrightarrow I+(e^{it}-1)P_{e_0\otimes f_0}\qquad\text{strongly}.
\]
Closedness of $G$ proves the assertion.
\end{proof}

\begin{prop}\label{prop:product}
Under the hypotheses of Lemma~\ref{lem:packet}, $G=U(\cH'\otimes\cH'')$.
\end{prop}

\begin{proof}
By Lemma~\ref{lem:packet}, $G$ contains $e^{itP_v}$ for every unit product vector $v$ and every $t\in\RR$. The
nonorthogonality graph of these vectors is connected. In fact, between $u\otimes v$ and $u'\otimes v'$ choose
$z\otimes z'$ with $z$ nonorthogonal to both $u,u'$ and $z'$ nonorthogonal to both $v,v'$; the two required edges then have nonzero
inner products. Product vectors span a dense subspace of the tensor product. Lemma~\ref{lem:span} proves the assertion.
\end{proof}

\begin{cor}\label{cor:modes}
Let $m\ge1$. Suppose a strongly closed unitary group on $L^2(\RR^m)$ contains every one-mode local unitary and the controlled position phases
$e^{i\kappa q_1q_j}$ for $2\le j\le m$, with a fixed $\kappa\neq0$. Then it is the full unitary group.
\end{cor}

\begin{proof}
Apply Proposition~\ref{prop:product} first to modes $1,2$, then to the already controlled block of the first two modes and mode $3$,
and continue. At each step the proposition is applied to the group of all unitaries $U$ on the modes considered so far with
$U\otimes I$ in the given group. This group is strongly closed, as in the proof of Corollary~\ref{cor:local}. The controlled phase at each step uses the first position coordinate of the block, exactly as in the lemma.
\end{proof}

\begin{proof}[Proof of Theorem~\ref{thm:strong}]
Let $G$ be the relative strong closure of $\Gamma_{b,m}$. Corollary~\ref{cor:local} gives every local unitary in $G$, and
Proposition~\ref{prop:gauss} gives $e^{8\pi iq_1q_2}\in G$. Permutations give $e^{8\pi iq_1q_j}$ for every $j\ge2$. Corollary~\ref{cor:modes} proves $G=U(\cH_m)$.

For the finite-rank formulation we may assume $P\neq0$. Let $(e_1,\dots,e_d)$ be an orthonormal basis of $P\cH_m$. A strong approximation satisfying
$\|(W-U)e_j\|<\varepsilon/\sqrt d$ for all $j$ gives $\|(W-U)P\|<\varepsilon$ by Cauchy--Schwarz. Conversely, approximation on all
such finite-dimensional test spaces is exactly strong density.
\end{proof}

Since $\cH_m$ is separable, every unitary is also a strong limit of a sequence of words. Indeed, for an orthonormal basis
$(e_j)$, choose $W_n$ with $\|(W_n-U)e_j\|<1/n$ for $j\le n$. Density of the finite span and $\|W_n-U\|\le2$ give strong
convergence.

\begin{rem}[The prefactor of $A$]\label{rem:prefactor}
The normalization of $A$ matters for exact word identities, but not for density. If $A$ is replaced by $zA$, $z\neq0$, and accordingly
$\zeta$ by $z^2\zeta$, then \eqref{eq:quadword} holds if and only if $z^6=1$. (So $A^3=I$ is sufficient for it, but not necessary.) Now let $|z|=1$ be arbitrary; the condition $z^6=1$ is not needed here. Let $G^{(z)}$
be the strong closure of the group generated by the operators $T_{ij}$, $zA_j$ and $P_\sigma$ on $\cH_m$, $m\ge2$. Every word in the original gates is
a scalar multiple of an element of this group. Scalars cancel in commutators, and products and inverses are strongly continuous on
the unitary group. So Theorem~\ref{thm:strong}, applied to the original gates, shows that $G^{(z)}$
contains $[U,V]_{\rm grp}$ for all $U,V\in U(\cH_m)$. For orthonormal vectors $v,h$ let $V$ exchange $v$ and $h$ and fix
$\{v,h\}^\perp$. Then $e^{itP_v}Ve^{-itP_v}V^{-1}=e^{itP_v}e^{-itP_h}\in G^{(z)}$. Letting $h$ run through an orthonormal sequence gives
$e^{itP_v}\in G^{(z)}$, and Lemma~\ref{lem:steps} with $\cK=\cH_m$ gives $G^{(z)}=U(\cH_m)$.
\end{rem}

\begin{rem}[Why no linear-combination gates are hidden in the proof]
Every operation that the proof applies is a product, an inverse or a strong limit of unitaries that belong to the relative
strong closure $G$ of the gate group. Operators such as $D_j$, $\cF_j$ and $R_j$ occur only as changes of coordinates in the
verification of identities. The first computations give the dressed reflections and the Gaussian operations multiplied by the
scalars $\zeta$ and $c^{\pm4}$. By \eqref{eq:zeta} and Proposition~\ref{prop:gauss}, $\zeta I\in\Gamma_{b,2}$ and
$c^4I\in G$, so these scalars are removed without leaving $G$. Products and inverses stay in $G$, and every strong limit of
unitaries that is used to produce a new element of $G$ has a unitary limit. The additions, commutators and norm limits of
bounded infinitesimal generators in Lemma~\ref{lem:lie} are implemented by norm-convergent products and limits of their
exponentials. For a prescribed finite set of test vectors and a
prescribed tolerance, each such nested limit can be replaced, successively, by a sufficiently accurate finite approximation. Strong
continuity of products and inverses on the unitary group then replaces all intermediate factors by finite words. Their
concatenation is one word. Thus neither a linear combination of gates nor a separately supplied continuous parameter is an
operation in the approximation model. The proof is qualitative and does not provide an efficient word-length bound.
\end{rem}

\section{An independent proof of irreducibility}\label{sec:irred}

This section proves Theorem~\ref{thm:irred} using the exact words of Section~\ref{sec:words} and the identities of
Section~\ref{sec:qdl}. It is independent of the strong-universality construction.

\subsection{Joint spectral separation despite periodicity}
For a bounded measurable function $f$ on $\RR^2$, denote multiplication by $f$ by $M_f$. Let
\[
\cE=\{M_f:f\in L^\infty(\RR^2),\ f(-x,-y)=f(x,y)\text{ a.e.}\}.
\]
This is the algebra of bounded even multiplication operators.

\begin{lem}\label{lem:sep}
On $L^2(\RR^2)$,
\begin{equation}\label{eq:sep}
W^*\bigl(M_{e^{6\pi ix^2}},M_{e^{6\pi iy^2}},M_{e^{6\pi i(y-x)^2}}\bigr)=\cE.
\end{equation}
\end{lem}

\begin{proof}
Let $\Theta:\RR^2\to\TT^3$ be the joint phase map in \eqref{eq:sep}. Suppose $\Theta(u,v)=\Theta(x,y)$. There are integers $n,m,k$
such that
\[
u^2=x^2+\frac n3,\qquad v^2=y^2+\frac m3,\qquad uv=xy+\frac k6.
\]
Indeed, the third equality follows by subtracting the squared-difference congruence from the first two square congruences. The
identity $u^2v^2=(uv)^2$ gives
\begin{equation}\label{eq:alg}
\frac m3x^2+\frac n3y^2-\frac k3xy+\frac{nm}{9}-\frac{k^2}{36}=0.
\end{equation}
For each nonzero integer triple $(n,m,k)$, the polynomial in \eqref{eq:alg} is not identically zero. Its zero set has
two-dimensional Lebesgue measure zero: this follows, for example, by regarding a nonzero polynomial as a polynomial in one variable
and applying Fubini outside the zero sets of its coefficients. Let $N$ be the countable union of these zero sets. Then $N$ is a
Borel null set invariant under $(x,y)\mapsto(-x,-y)$.

For $(x,y)\notin N$, equality of joint phases forces $n=m=k=0$. The two rank-one Gram matrices
\[
\begin{pmatrix}u^2&uv\\uv&v^2\end{pmatrix},\qquad\begin{pmatrix}x^2&xy\\xy&y^2\end{pmatrix}
\]
therefore agree, and $(u,v)=(x,y)$ or $(-x,-y)$. The axes are included in $N$, so the Borel set
\[
E_+=\{(x,y)\notin N:x>0\}
\]
contains exactly one representative of each such pair. The restriction $\Theta|_{E_+}$ is a Borel injection. By the Borel inverse
theorem for standard Borel spaces \cite[Corollary~15.2]{Kechris},
its image is Borel and its inverse on that image is Borel. It follows
that every bounded even Borel function, modulo $N$, is $h\circ\Theta$ for a bounded Borel function $h$ on $\TT^3$. Bounded
measurable functions have Borel representatives modulo null sets. The joint bounded Borel functional calculus gives the inclusion of
$\cE$ in the left side of \eqref{eq:sep}. The reverse inclusion holds because all three generators are even.
\end{proof}

\begin{cor}\label{cor:U}
Put $\cU=(\cF\otimes\cF)D^{-1}$ and $\cN=\cU\cM_{b,2}\cU^{-1}$. Then
\begin{equation}\label{eq:EinN}
\cE\subseteq\cN.
\end{equation}
In particular $e^{itH_1^2},e^{itH_2^2},e^{itH_1H_2}\in\cM_{b,2}$ for every $t\in\RR$.
\end{cor}

\begin{proof}
The transformation $\cU$ carries the three unitaries in Proposition~\ref{prop:quad} to the three multipliers in Lemma~\ref{lem:sep}.
Every displayed continuous quadratic phase is an even bounded function of the two joint momentum variables.
\end{proof}

\begin{rem}
There is no claim that one periodic function of a single continuous variable recovers that variable. Here the three integer
ambiguities are constrained by the rank-one identity $u^2v^2=(uv)^2$. Nontrivial ambiguities occur only on the countable union of
algebraic curves in \eqref{eq:alg}. This joint spectral argument is the step that uses the full algebra $\cM_{b,2}$ beyond the functional
calculus of a single gate.
\end{rem}

\subsection{The conjugated rotation and its kernel}
In one mode define the unitary
\begin{equation}\label{eq:B}
B=\cF\Phi(q)^{-1}A\Phi(q)\cF^{-1}.
\end{equation}
Thus $B_1,B_2\in\cN$. Let $\Pi$ denote one-mode parity in this subsection.

\begin{lem}\label{lem:kernel}
The distribution kernel of $B$, restricted to the open set $x+y\neq0$, is the smooth nowhere-zero function
\begin{equation}\label{eq:beta}
\beta(x,y)=c\,d_b^{-2}e^{2\pi ixy}\frac{\Phi(x)\Phi(y)}{\Phi(x+y-c_b)}.
\end{equation}
Its modulus satisfies, for $x+y\neq0$,
\begin{equation}\label{eq:betamod}
|\beta(-x,-y)|=e^{\pi Q(x+y)}|\beta(x,y)|,\qquad Q=b+b^{-1}>0.
\end{equation}
\end{lem}

\begin{proof}
The inversion identity and the Fourier conjugation rules first give the bounded operator identity
\begin{equation}\label{eq:Bop}
B=c\,d_b^{-2}\Phi(p)\Phi(q)\cF^{-1}.
\end{equation}
To obtain the kernel without interchanging conditionally convergent integrals, we factor this expression using the operator
pentagon identity. Write $E_q=e^{i\pi q^2}$ and $E_p=e^{i\pi p^2}$. Inversion gives
\begin{align*}
\Psi(-q)\Psi(-p)\Psi(q)\Pi&=d_b^{-6}\Phi(q)E_q^{-1}\Phi(p)E_p^{-1}\Phi(-q)E_q^{-1}\Pi\\
&=d_b^{-6}\Phi(q)\Phi(p+q)\Phi(p)E_q^{-1}E_p^{-1}E_q^{-1}\Pi\\
&=d_b^{-6}e^{-i\pi/4}\Phi(p)\Phi(q)\cF^{-1}.
\end{align*}
For the second equality, use $E_p^{-1}(-q)E_p=p-q$ and $E_q^{-1}pE_q=p+q$, hence $E_q^{-1}(p-q)E_q=p$. For the third, use \eqref{eq:pent} and the inverse of the Fresnel
formula, $E_q^{-1}E_p^{-1}E_q^{-1}=e^{-i\pi/4}\cF$. Consequently,
\begin{equation}\label{eq:Bpsi}
B=c\,d_b^4e^{i\pi/4}\Psi(-q)\Psi(-p)\Psi(q)\Pi.
\end{equation}
The kernel of $\Psi(-p)\Pi$ is the well-defined distribution $\widehat\Psi(x+y)$, and $\Psi(q)\Pi=\Pi\Psi(-q)$. Thus \eqref{eq:Bpsi} has kernel
\[
c\,d_b^4e^{i\pi/4}\Psi(-x)\Psi(-y)\widehat\Psi(x+y).
\]
Apply \eqref{eq:FTPsi}, use $\zeta_o=d_b^2e^{i\pi/4}$, and use inversion for the two real factors. This proves \eqref{eq:beta} away
from $x+y=0$. Smoothness and nonvanishing there also follow from the location of the zeros and poles of $\Phi$. Finally, $|c|=|d_b|=|\Phi(x)|=1$
for real $x$, so \eqref{eq:modasym} proves \eqref{eq:betamod}.
\end{proof}

\subsection{Elimination of the full bounded commutant}
Let $\cP$ be simultaneous parity on $L^2(\RR^2)$: $(\cP\psi)(x,y)=\psi(-x,-y)$.

\begin{lem}\label{lem:comm}
Every $Y\in\cE'$ has a unique representation
\begin{equation}\label{eq:Yrep}
Y=M_f+M_g\cP,\qquad f,g\in L^\infty(\RR^2).
\end{equation}
\end{lem}

\begin{proof}
Use the half-plane $\Omega=\{x>0\}$ as a measurable representative set for simultaneous parity, ignoring the null line $x=0$. The
unitary identification
\[
L^2(\RR^2)\longrightarrow L^2(\Omega;\CC^2),\qquad \psi\longmapsto\begin{pmatrix}\psi(x,y)\\ \psi(-x,-y)\end{pmatrix}
\]
carries $\cE$ to all scalar multiplication operators $M_h\otimes I_2$. Their commutant consists of essentially bounded measurable
$2\times2$ matrix fields. Indeed, each of the four entries must commute with all scalar multipliers on $L^2(\Omega)$ and hence is
itself a multiplier. For completeness, this last fact follows by commuting with characteristic projections: on finite-measure sets
an operator commuting with all such projections acts on simple functions by multiplication by its value on the constant function,
and an exhaustion patches these multipliers together with the bound given by the operator norm. The diagonal entries define $f$ on
the two half-planes and the off-diagonal entries define $g$. This proves \eqref{eq:Yrep} and uniqueness.
\end{proof}

\begin{prop}\label{prop:scalar}
If $Y\in\cE'$ commutes with $B_1$ and $B_2$, then $Y$ is scalar.
\end{prop}

\begin{proof}
Write $Y=M_f+M_g\cP$ as in Lemma~\ref{lem:comm}. Let $Q_+$ and $Q_-$ be multiplication by the characteristic functions of $y>0$ and
$y<0$. These are auxiliary projections; whether they belong to $\cN$ plays no role. The operators $B_1$ and $M_f$ preserve these two half-spaces,
whereas $M_g\cP$ exchanges them. The diagonal blocks and off-diagonal blocks of $[Y,B_1]=0$ therefore vanish separately:
\begin{equation}\label{eq:blocks}
[M_f,B_1]=0,\qquad [M_g\cP,B_1]=0.
\end{equation}

The first equality gives, for almost every $(x,z,y)$ with $x+z\neq0$,
\begin{equation}\label{eq:fcond}
(f(x,y)-f(z,y))\beta(x,z)=0.
\end{equation}
Here and in the next comparison, the kernel calculation can be justified by multiplying on the left and right by characteristic
functions of bounded intervals in $x,z$ whose product stays a positive distance from $x+z=0$. On each such rectangle, the localized
kernel is smooth and bounded, so equality of the localized operators gives equality of their ordinary measurable kernels. A
countable family of these rectangles covers the complement of the singular line. Disintegration in $y$ and Fubini then give the
asserted almost-everywhere statements. No assertion about the singular kernel on the line is needed.

By Lemma~\ref{lem:kernel}, \eqref{eq:fcond} implies that $f(x,y)=h(y)$ almost everywhere, for some bounded measurable $h$.

The second equality in \eqref{eq:blocks} gives
\begin{equation}\label{eq:gcond}
g(x,y)\beta(-x,-z)=\beta(x,z)g(z,y)\qquad\text{for a.e. }(x,z,y)\text{ with }x+z\neq0.
\end{equation}
For example, both sides follow by comparing the coefficients of $\psi(-z,-y)$ in the two operator products. Equivalently, multiply
the commutator by $\cP$ on the right and compare the kernels of $M_g(\cP B_1\cP)=B_1M_g$. Taking absolute values in \eqref{eq:gcond}
and using \eqref{eq:betamod} gives
\begin{equation}\label{eq:gmod}
|g(x,y)|=e^{-\pi Q(x+z)}|g(z,y)|.
\end{equation}
Interchange $x$ and $z$ and apply the same identity. We obtain
\[
\bigl(1-e^{-2\pi Q(x+z)}\bigr)|g(x,y)|=0\qquad\text{for almost every }(x,z,y).
\]
Since $Q>0$, the factor in parentheses is nonzero off the null plane $x+z=0$. Fubini implies $g=0$ almost everywhere.

We have proved $Y=M_{h(y)}$. Commutation with $B_2$ and the same nonvanishing-kernel argument now give
\[
(h(y)-h(w))\beta(y,w)=0\qquad\text{for a.e. }(y,w),
\]
so $h$ is constant. Hence $Y$ is scalar.
\end{proof}

\begin{proof}[Proof of Theorem~\ref{thm:irred}]
First let $m=2$ and $X\in\Gamma_{b,2}'=\cM_{b,2}'$. With the unitary $\cU$ of Corollary~\ref{cor:U}, set $Y=\cU X\cU^{-1}$. Then
$Y\in\cN'$. By \eqref{eq:EinN}, $Y\in\cE'$, and $Y$ commutes with $B_1,B_2\in\cN$. Proposition~\ref{prop:scalar} makes $Y$, and
hence $X$, scalar. The bicommutant theorem gives $\cM_{b,2}=\cB(\cH_2)$.

For $m>2$, let $X\in\Gamma_{b,m}'$ and fix a pair of modes. The gates on this pair are the two-mode gates tensored with the identity on
the remaining modes. For vectors $e,e'\in L^2(\RR^{m-2})$ in the remaining modes define $X_{e,e'}\in\cB(\cH_2)$ by
\[
\langle\xi,X_{e,e'}\eta\rangle=\langle\xi\otimes e,X(\eta\otimes e')\rangle\qquad(\xi,\eta\in\cH_2).
\]
Since $X$ commutes with $\gamma\otimes I$ for every $\gamma\in\Gamma_{b,2}$, the operator $X_{e,e'}$ commutes with every such $\gamma$, so it is scalar by the
case $m=2$. Hence $X$ commutes with $Z\otimes I$ for every $Z\in\cB(\cH_2)$. In particular, $X$ commutes with every bounded operator
on a single mode. Products of one-mode matrix units give all matrix units in a product orthonormal basis. Their finite linear span is
strongly dense in $\cB(\cH_m)$, since $P_nZP_n\to Z$ strongly for finite-rank coordinate projections $P_n\uparrow I$ and every bounded
$Z$. Thus $X$ commutes with $\cB(\cH_m)$, so it is scalar. The bicommutant theorem gives $\cM_{b,m}=\cB(\cH_m)$.
\end{proof}

The irreducibility proof establishes scalarity of the full bounded commutant directly; it does not assume that an arbitrary
commutant element is Gaussian, compact, or regular in the position or momentum variables.

\section{Consequences of strong universality}\label{sec:conseq}

A unitary group is called \emph{primitive} if it preserves no orthogonal decomposition $\cH=\bigoplus_{j\in J}\mathcal L_j$ into two or
more nonzero closed subspaces by permuting its summands. In a separable Hilbert space every such decomposition is countable.

\begin{cor}[Approximation by convex combinations of words]\label{cor:convex}
Let $b>0$, $m\ge2$, and let $Z\in\cB(\cH_m)$ satisfy $\|Z\|\le1$. For every finite-rank orthogonal projection $P_0$ and every
$\epsilon>0$ there are words $W_1,\dots,W_r\in\Gamma_{b,m}$ and weights $t_j\ge0$ with $\sum_jt_j=1$ such that
$a=\sum_jt_jW_j$ satisfies $\|(a-Z)P_0\|<\epsilon$. If $P_n\uparrow I$ is any sequence of finite-rank projections, such
convex combinations can be chosen with $a_n\to Z$ strongly.
\end{cor}

\begin{proof}
By the Russo--Dye theorem \cite{RD}, the closed unit ball of $\cB(\cH_m)$ is the norm-closed convex hull of $U(\cH_m)$. Choose a
convex combination $\sum_jt_jU_j$ of unitaries with $\|Z-\sum_jt_jU_j\|<\epsilon/2$, and, by Theorem~\ref{thm:strong}, words $W_j\in\Gamma_{b,m}$
with $\|(W_j-U_j)P_0\|<\epsilon/2$. Then $\|(a-Z)P_0\|<\epsilon$. For the last assertion choose $a_n$ with $P_0=P_n$ and error less
than $1/n$. For $\psi\in\cH_m$,
\[
\|(a_n-Z)\psi\|\le n^{-1}\|\psi\|+2\|(I-P_n)\psi\|\longrightarrow0.
\qedhere
\]
\end{proof}

\begin{cor}[Primitivity and absence of antiunitary symmetry]\label{cor:prim}
For every $b>0$ and every integer $m\ge2$:
\begin{enumerate}
\item[(a)] the group $\Gamma_{b,m}$ is primitive;
\item[(b)] there is no antiunitary $J$ on $\cH_m$ such that $JWJ^{-1}$ is a scalar multiple of $W$ for every $W\in\Gamma_{b,m}$.
\end{enumerate}
\end{cor}

\begin{proof}
(a) Fix an orthogonal decomposition $\cH_m=\bigoplus_{j\in J}\mathcal L_j$ with at least two nonzero summands, and let $\cS$ be the group of
unitaries that permute its summands. Let $V_n\in\cS$ converge strongly to a unitary $V$. For a unit vector $\xi\in\mathcal L_j$, the
vectors $V_n\xi$ lie in summands $\mathcal L_{\pi_n(j)}$ and form a Cauchy sequence. Unit vectors in different summands are at distance
$\sqrt2$, so $\pi_n(j)$ is eventually constant, say equal to $\pi(j)$, and $V\mathcal L_j\subseteq\mathcal L_{\pi(j)}$. Applying the same argument
to $V_n^{-1}\to V^{-1}$ gives $V^{-1}\mathcal L_{\pi(j)}\subseteq\mathcal L_j$, so $V\mathcal L_j=\mathcal L_{\pi(j)}$. Thus $\cS$ is strongly closed. It is a
proper subgroup, since a unitary mapping a unit vector of one summand to the normalized sum of unit vectors in two different
summands does not belong to $\cS$. If $\Gamma_{b,m}\subseteq\cS$, Theorem~\ref{thm:strong} would give $U(\cH_m)\subseteq\cS$, a contradiction.

(b) The map $U\mapsto JUJ^{-1}$ is strongly continuous on $U(\cH_m)$. If $JWJ^{-1}\in\TT W$ for every $W\in\Gamma_{b,m}$, then by
Theorem~\ref{thm:strong} and compactness of $\TT$, $JUJ^{-1}\in\TT U$ for every unitary $U$. Take $U=e^{itP_v}$ with $v$ a unit
vector and $t\in(0,\pi)$, and write $JUJ^{-1}=\lambda U$. Since $J$ is antiunitary, $JUJ^{-1}=e^{-itP_{Jv}}$ acts as the identity on
$(Jv)^\perp$, while $\lambda U$ acts as $\lambda$ on $v^\perp$; comparing on the nonzero subspace $v^\perp\cap(Jv)^\perp$ gives
$\lambda=1$. Then $e^{-itP_{Jv}}=e^{itP_v}$, whose spectra $\{1,e^{-it}\}$ and $\{1,e^{it}\}$ differ.
\end{proof}

\begin{rem}
By Theorem~\ref{thm:strong}, every unitary is a strong limit of words. For instance, with the unit vector $h(x)=e^{-\pi|x|^2/2}$ in $L^2(\RR^m)$,
the Gaussian rank-one phase $I+(e^{2\pi i\sqrt2}-1)|h\rangle\langle h|$ is such a limit.
\end{rem}

\begin{rem}[A discrete quadratic subgroup]
The three commuting words of \eqref{eq:threephases} do not by themselves supply continuous quadratic times. For $m=2$, in the coordinates of
Corollary~\ref{cor:U}, a product of integer powers of them is the operator $N_S$ of multiplication by $e^{6\pi ix^{\mathsf T}Sx}$,
$x\in\RR^2$, with $S\in\Sym_2(\ZZ)$, and all of $\Sym_2(\ZZ)$ occurs. For the unit vector $h(x)=e^{-\pi|x|^2/2}$ one has $|\langle h,N_Sh\rangle|=\det(I+36S^2)^{-1/4}\le37^{-1/4}$ for
$S\neq0$, since integrality gives $\Tr(S^2)\ge1$. Hence
$\inf_{|\lambda|=|\mu|=1}\|(\lambda N_S-\mu N_{S'})h\|\ge\sqrt{2-2\cdot37^{-1/4}}$ whenever $S\neq S'$, and the projective group
generated by the three words is discrete in the strong operator topology. So one has to leave this subgroup to obtain
continuous quadratic times; the constructions of Sections~\ref{sec:ctrl}--\ref{sec:global} do this.
\end{rem}

\section*{Statement on the use of AI}
Generative AI models (Claude and ChatGPT) were used extensively throughout the project, including in drafting proofs and text.
The authors have verified all proofs and take full responsibility for the content.

\end{document}